%% file: main.tex
\documentclass[letterpaper,twocolumn,10pt]{article}
\usepackage{usenix-2020-09}

\usepackage{listings}
\usepackage{caption}
\usepackage{xcolor}
\usepackage{mdframed}
\usepackage{tikz}
\usepackage{amsmath}
\usepackage{url}
\usepackage{hyperref}
\usepackage{tcolorbox}
\usepackage[utf8]{inputenc}
\usepackage{tabularx}
\usepackage{xcolor}

\usepackage[utf8]{inputenc}
\usepackage{tikz}

\input{commands}

\begin{document}

\date{}

\title{Software Supply Chain Attacks against Real-Time 3D Engines}
\title{Uncovering Implicit Execution Paths for Supply Chain Attacks in Real-Time 3D Engines}
\title{\Large \bf Systematic Discovery and Exploitation of Implicit Execution Paths in \\ Real-Time 3D Engines}

\author{
{\rm Argha Dhar}\\
Arizona State University
\and
{\rm Sudipa Roy}\\
University of Wyoming
\and
{\rm Peicong Wu}\\
Independent Researcher
\and
{\rm Scott Mountjoy}\\
Arizona State University
\and
{\rm Muslum Ozgur Ozmen}\\
Arizona State University
}

\maketitle

\begin{abstract}

Real-Time 3D Engines (\systems), such as Unity and Unreal Engine (UE), support interactive software across gaming, simulation, and AR/VR applications. They increasingly rely on third-party pre-built packages, which \systems process during import and build workflows. 
This processing can invoke package-controlled logic in the development environment, exposing execution paths through which third-party code can run during routine development operations.

In this paper, we systematically analyze \system import and build workflows to understand where third-party package code can enter engine-controlled processing. We recover engine-invoked callbacks and construct an Import-Build Pipeline Model (\IBM). This analysis reveals a recurring class of callbacks that are (1) automatically invoked during import or build, (2) overridable by third-party packages, and (3) executed in a privileged editor context. We define such callbacks as Implicit Overridable Callbacks (\ATFs). Building on them, we develop Automated Malicious Package Generation (\AEG), which identifies specific \ATFs and constructs packages to execute malicious logic.

We apply our \ATF identification and \AEG pipeline to Unity, UE, and Godot. Our \ATF identification recovers 85/88 ground-truth \ATFs with 100\% precision and 96.59\% recall. We evaluate the malicious packages against four classes of detection tools and find that they do not detect \ATF-based execution semantics. Lastly, we propose \mitigation, which reports security-sensitive capabilities reachable through \ATF overrides. Applied to 2,906 open-source packages, \mitigation identifies such capabilities in 60 packages, including two findings confirmed through maintainer disclosures.

\end{abstract}

\input{intro}

\input{Background}

\input{Threat_Model}

\input{Motivation}

\input{System}

\input{amg}

\input{Evaluation}

\input{miti}
\input{Discussion}

\input{related}

\input{conclusion}
\input{openscience}

\bibliographystyle{plain}
\bibliography{bib/references}

\input{Appendix}

\end{document}

%% file: commands.tex
\usepackage{amsthm}

\usepackage{comment}
\usepackage{threeparttable}
\usepackage{multirow}
\usepackage{booktabs} %
\usepackage{pifont}   %
\usepackage{xcolor}   %

\usepackage{booktabs,tabularx,multirow,makecell}
\usepackage{pifont}            %
\usepackage{xcolor}            %
\usepackage{graphicx}
\usepackage{caption}

\usepackage{pifont}
\usepackage{ragged2e}
\usepackage{ragged2e}
\tcbuselibrary{skins}

\usepackage{caption}

\usepackage{color}
\usepackage{mdframed}
\usepackage{tikz}
\usepackage{amsmath}
\usepackage{url}
\usepackage{hyperref}
\usepackage{tcolorbox}
\usepackage[utf8]{inputenc}
\usepackage{tabularx}
\usepackage[utf8]{inputenc}
\usepackage{tikz}
\usepackage{threeparttable}
\usepackage{booktabs}

\usepackage{algorithm}
\usepackage{algpseudocode} 
\usepackage{multirow}

\usepackage{booktabs}
\usepackage{hyperref}
\usepackage{array}
\usepackage{graphicx}
\usepackage[utf8]{inputenc}
\usepackage[T1]{fontenc}
\usepackage{xcolor}
\usepackage{listings}

\definecolor{addcolor}{rgb}{0.9,1,0.9}
\definecolor{deletecolor}{rgb}{1,0.9,0.9}

\makeatletter
\def\thm@space@setup{\thm@preskip=1.5pt
\thm@postskip=1.5pt}
\makeatother

\usepackage{graphicx}
\usepackage{algorithm}
\usepackage{algpseudocode}%

\usepackage{tikz}
\usepackage{amsfonts}
\usepackage{ifthen}

\def\BibTeX{{\rm B\kern-.05em{\sc i\kern-.025em b}\kern-.08em
    T\kern-.1667em\lower.7ex\hbox{E}\kern-.125emX}}
    
\def\BibTeX{{\rm B\kern-.05em{\sc i\kern-.025em b}\kern-.08em
    T\kern-.1667em\lower.7ex\hbox{E}\kern-.125emX}}
    
\usepackage{subcaption}
\usepackage{gensymb}
\usepackage{pifont}
\newcommand{\xmark}{\ding{55}}%

\newboolean{commentsOn}
\setboolean{commentsOn}{true}

\ifthenelse{\boolean{commentsOn}}{\newcommand{\argha}[1]{{\color{red} #1}}}
{\newcommand{\argha}[1]{}}

\ifthenelse{\boolean{commentsOn}}{\newcommand{\new}[1]{{\color{blue} #1}}}
{\newcommand{\new}[1]{}}

\ifthenelse{\boolean{commentsOn}}{\newcommand{\ozgur}[1]{{\color{blue}{\bf OO:} #1}}}
{\newcommand{\ozgur}[1]{}}

\ifthenelse{\boolean{commentsOn}}{\newcommand{\harun}[1]{{\color{orange}{\bf HO:} #1}}}
{\newcommand{\harun}[1]{}}

\newcommand{\system}{{\textsc{\small{RT3DE}}}\xspace}
\newcommand{\systems}{{\textsc{\small{RT3DEs}}}\xspace}
\newcommand{\systemss}{{\textsc{\small{RT3DE's}}}\xspace}
\newcommand{\mitigation}{{\textsc{\small{IMPGuard}}}\xspace}

\newcommand{\ATFs}{{\textsc{\small{IMPs}}}\xspace}
\newcommand{\ATF}{{\textsc{\small{IMP}}}\xspace}

\newcommand{\IBM}{{\textsc{\small{IBM}}}\xspace}

\newcommand{\AEG}{{\textsc{\small{AMG}}}\xspace}

\newcommand{\warn}{\textcolor{orange}{\textbf{!}}}

\ifthenelse{\boolean{commentsOn}}{\newcommand{\revv}[1]{{\color{purple} {\bf Reviewer:} #1}}}
{\newcommand{\revv}[1]{}}

\usepackage{xspace}

\usepackage[scaled=.8]{beramono}

\DeclareRobustCommand*\circled[1]{\tikz[baseline=(char.base)]{ \node[shape=circle,draw,color=white,fill=black,inner sep=0.5pt] (char){#1};}}
\DeclareRobustCommand*\circledRed[1]{\tikz[baseline=(char.base)]{ \node[shape=circle,draw,color=white,fill=red,inner sep=0.5pt, font=\bfseries] (char){#1};}}

\def\eg{{e.g.},~}

\usepackage{microtype}
\usepackage{enumitem}
\usepackage{booktabs}

\newcommand{\shortsectionBf}[1]{\vspace{2pt}
\noindent {\bf #1}}
\newcommand{\shortsectionEmph}[1]{\vspace{1pt}
\noindent {\em #1}}

\usepackage{setspace} %

\usepackage{hyperref}

\mathchardef\mhyphen="2D

\definecolor{mGreen}{rgb}{0,0.6,0}
\definecolor{mGray}{rgb}{0.5,0.5,0.5}
\definecolor{mPurple}{rgb}{0.58,0,0.82}
\definecolor{backgroundColour}{rgb}{0.95,0.95,0.92}

\usepackage{listings}

\lstdefinestyle{CStyle}{
    commentstyle=\color{mGreen},
    keywordstyle=\color{magenta},
    numberstyle=\tiny\color{mGray},
    stringstyle=\color{mPurple},
    basicstyle=\scriptsize,
    breakatwhitespace=false,         
    breaklines=true,                 
    captionpos=b,                    
    keepspaces=true,                 
    numbers=left,                    
    numbersep=4pt,                  
    showspaces=false,                
    showstringspaces=false,
    showtabs=false,                  
    tabsize=2,
    frame=tb,
    xleftmargin=1em,
    framexleftmargin=0.6em,
    language=C
}

\usepackage{xurl}

\definecolor{deletecolor}{RGB}{255, 200, 200}
\definecolor{addcolor}{RGB}{200, 255, 200}
\definecolor{commentcolor}{RGB}{121, 121, 121}
\definecolor{stringcolor}{RGB}{236, 196, 141}
\definecolor{variablecolor}{RGB}{130, 170, 255}

\definecolor{highlightcolor}{RGB}{245, 245, 245} %
\definecolor{framecolor}{RGB}{80, 80, 80} %
\definecolor{titlecolor}{RGB}{255, 255, 255} %
\definecolor{titlebgcolor}{RGB}{80, 80, 80} %

%% file: intro.tex
\section{Introduction}
\label{sec:intro}

The game development industry has evolved into a fast-growing sector~\cite{grandview2025videogame}. It now supports applications in education, architecture, industrial simulation, augmented and virtual reality (AR/VR), fitness~\cite{Balla2023,Pai2022,ROSTAMI2025101118, hogan_virtual_production_2024, holfeld2023relevance,sadeckas2024godot}, reflecting their transition into Real-Time 3D Engines (\systems).

Development in these environments increasingly relies on third-party pre-built packages that provide reusable code and asset contents, including scripts, models, textures, animations, and scenes. Official \system marketplaces contain large collections of such packages, while additional packages are distributed through public repositories such as GitHub~\cite{gamedevthings_unity_stats,cgchannel_fab_launch,lanters_awesome_unity_packages,cecere2025awesomeunity,michidk2025unityscripts,insthync2025awesomeunity3d,nielson2025awesomeunity,unitycommunity2025awesome}. This reliance on pre-built external components establishes a software supply chain (SSC) within the \system ecosystem.

Third-party packages are actively processed by the \system during development. When a developer imports a package, the \system parses, transforms, registers, and integrates its components into the project. When the project is then built, the \system again processes the project and package components before producing the final application binary. These import and build pipelines support extensibility and automated development, but they also create security-relevant executions, as third-party package-supplied logic may be invoked during engine-controlled processing. 
Routine asset import or project build can invoke code supplied by third-party packages with editor privileges. Such packages may also conceal malicious code within ordinary assets through steganography~\cite{wendzel2025generic}.

Existing SSC research has primarily studied compromised dependencies and updates, malicious packages, source-code vulnerabilities, and build-artifact integrity~\cite{zhang2025s,duan2020towards,zimmermann2019small,sejfia2022practical,zahan2022weak,mirsky2023vulchecker,fourne2023flossing}. 
Implicit execution of third-party code is also present in other software ecosystems, such as package installation scripts in npm~\cite{duan2020towards,zahan2022weak} and event-driven extensions in IDEs~\cite{lin2024untrustide}. However, how \systems invoke package-supplied code during asset import and project build remains insufficiently understood. These workflows can invoke third-party callback implementations with editor privileges without requiring the compromise of an existing dependency. We investigate how these execution paths arise across \systems and characterize their security implications.
Recent incidents and security reports demonstrate the security risks associated with third-party packages in \system ecosystems. GodLoader used Godot to distribute cross-platform malware~\cite{lakshmanan2024godot_godloader}, while the \texttt{unreal-engine-material-editor} package was identified as a malicious npm package~\cite{snykUnrealEngineMaterialEditor2025}. Unity has also reported security risks associated with dependency confusion and untrusted AssetBundles~\cite{unityUPMDependencyConfusion2021}. These cases demonstrate the importance of third-party package security in \systems. However, they do not systematically examine how engines invoke package-supplied code during import and build processing.

In this paper, we systematically analyze \system import and build pipelines to understand where third-party package code can enter engine-controlled processing. We first recover engine-invoked callbacks from  import and build workflows and use them to construct an Import-Build Pipeline Model (\IBM). Applying this analysis across \systems reveals a recurring form of package-controlled execution in which \systems invoke callbacks whose implementations can be supplied by third-party packages. We characterize callbacks that satisfy three properties as Implicit Overridable Callbacks (\ATFs): (1) automatically invoked during routine import or build processing, (2) externally overridable by third-party packages, and (3) executed in a privileged editor context.
Although \ATFs enable extensibility for developers, they also allow adversaries to inject malicious logic into the \system.

To demonstrate how adversaries can exploit \ATFs, we design 
Automated Malicious Package Generation (\AEG). \AEG applies \ATF identification to recover callbacks for a target import or build execution and dynamically validate their external overridability, producing an \ATF database. It then uses \ATFs as engine-invoked execution points to construct malicious prebuilt packages. Import-time \ATFs enable package-controlled logic to execute in the developer environment, while build-time \ATFs modify project state during build processing so that attacker-controlled logic persists into the final application. 

We evaluate our methodology on Unity, UE, and Godot, which together represent widely used proprietary and open-source \system architectures and account for approximately 84\% of game releases on Steam in 2024~\cite{sensortower2025_biggameengines}. We construct a ground-truth set of 88 \ATFs across their import and build pipelines. Our trace-based dynamic identification, which recovers callbacks from import/build workflows and validates their overridability, identifies 85/88 \ATFs with 100\% precision and 96.59\% recall. 
We further evaluate generated packages against four classes of detection tools: \system-specific analyzers, language-level analyzers, platform-level malware detectors, and steganography detectors. Our results show that these tools do not capture the \ATF-based execution semantics, including when payload concealment is removed.

Finally, we propose \mitigation, an \ATF-aware analysis framework that reports security-sensitive capabilities reachable through \ATF overrides in third-party packages. Applied to 2,906 open-source packages, \mitigation identifies such capabilities in 60 packages. 
Lastly, we disclosed our findings to engine vendors, tool maintainers, and maintainers of the flagged packages. Our disclosures resulted in acknowledgments and mitigation efforts.

In this paper, we make the following contributions:
\begin{itemize}
\setlength{\itemsep}{0pt}
\item \textbf{Systematic Analysis of \system Import and Build Pipelines.}
We reconstruct and analyze import and build processing across Unity, UE, and Godot through the \IBM. This cross-engine analysis reveals and characterizes \ATFs as automatically invoked, externally overridable callbacks that execute in a privileged editor context.

\item \textbf{Automated Malicious Package Generation.}
We develop \AEG, which operationalizes the \ATF definition over recovered callbacks to identify confirmed \ATFs and then uses them to construct malicious pre-built packages for import and build processing.

\item \textbf{Cross-Engine Evaluation.}
We show that our trace-based IMP identification achieves 100\% precision and 96.59\% recall across the three evaluated RT3DEs. We demonstrate the security implications of IMPs through 12 PoC attacks and evaluate the limitations of existing detection tools in identifying IMP-based execution.

\item \textbf{\mitigation and Responsible Disclosure.}
We propose \mitigation to report security-sensitive capabilities reachable through \ATFs. \mitigation flags 60 of 2906 third-party packages. Our findings led to acknowledgments from all notified vendors and mitigation efforts in GDScript-Toolkit and SonarQube.
\end{itemize}

%% file: Background.tex
\section{Background}
\label{sec:background}

\systems are integrated software environments for creating interactive, real-time applications across domains such as gaming, AR/VR, industrial simulation, education, and visualization~\cite{Balla2023,Pai2022,ROSTAMI2025101118,hogan_virtual_production_2024,holfeld2023relevance,sadeckas2024godot}. Unlike traditional development engines that rely on code-based programming for static interfaces or predefined workflows, \systems provide a unified environment that integrates a visual editor, rendering engine, physics simulation, 2D/3D object handling, and scripting. This enables developers to prototype, test, and deploy applications across desktop, mobile, and immersive platforms. 

\system developers commonly import third-party packages containing assets and scripts, which the \system processes and integrates into the project. During import, the \system parses and converts package contents, registers scripts, and may invoke editor-side logic as part of its processing.
\systems may invoke built-in or custom callbacks at different stages of their workflows. We use \textit{callback} to refer to a function or method that the \system invokes during import, build, or runtime processing, either to perform routine workflow operations or to execute developer-supplied logic that customizes the workflow. Package-supplied scripts may implement or override such callbacks to extend \system behavior.

Scripts provide the mechanism for extending \system functionality and broadly fall into two categories: (1) editor scripts, which execute within the development environment and support editor-side processing and automation, and (2) application scripts, which define runtime behavior that can be incorporated into the final build. We provide a detailed discussion of script types and execution semantics in Appendix~\ref{sec:workflow}.

%% file: Threat_Model.tex
\section{Threat Model}
\label{sec:threatmodel}

\begin{figure}[t]
  \centering
  \includegraphics[width=.9\columnwidth]{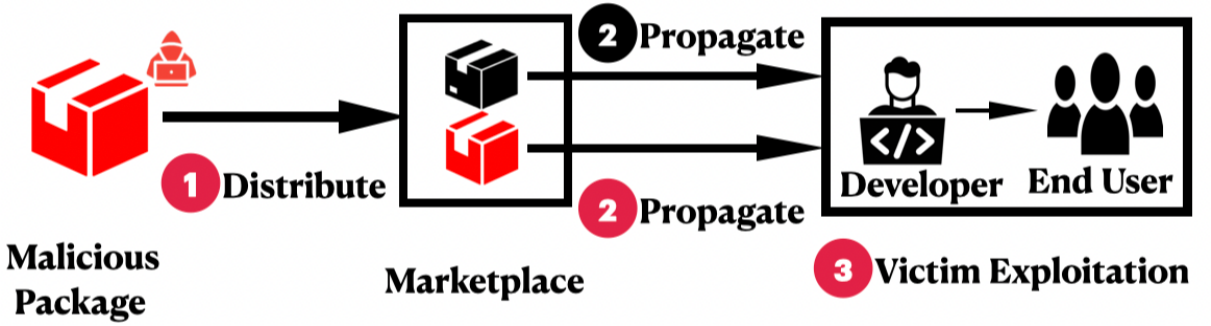}
  \caption{Attack Overview}
  \label{fig:threatmodel}
\end{figure}

We consider an adversary who aims to exploit \systemss package import and build-time workflows through the software supply chain channel by distributing malicious pre-built packages, consistent with established MITRE supply-chain attack techniques~\cite{mitre_T1195,mitre_T1474}. 
As illustrated in Figure~\ref{fig:threatmodel}, the adversary constructs a malicious package that provides seemingly useful functionality and contains attacker-controlled logic (\circled{1}).
As RT3DE developers routinely rely on third-party packages, Unity’s 2023 Gaming Report reports that 62\% of developers use between five and fourteen third-party asset packages in their games~\cite{unity2023gamingreport,unity2020sharing, lanters_awesome_unity_packages,cecere2025awesomeunity,michidk2025unityscripts,insthync2025awesomeunity3d,nielson2025awesomeunity,unitycommunity2025awesome} (\circled{2}), the malicious package propagates into the developer \system environment (\circledRed{2}).
Lastly, the malicious package exploits the developers, and the infected application propagates to end users (\circledRed{3}).

\shortsectionBf{Adversary Goal.} 
First, the adversary aims to execute attacker-controlled logic during package processing in the developer's privileged editor context, enabling consequences such as credential theft, project-data access, or remote code execution. Second, the adversary aims to modify the project so that attacker-controlled logic is incorporated into a final application. If the affected application is distributed and executed, the attack can extend to end-user systems, such as desktop, mobile, and VR platforms, causing both cyber consequences (\eg ransomware, credential theft) or physical consequences (\eg inducing disorientation or falls in VR environments).

\shortsectionBf{Adversary Capabilities.} 
We assume the adversary creates a package that includes malicious scripts to conduct attacks against developers and end users. The adversary can distribute a new package whose callbacks run during routine processing without replacing a trusted package or manipulating dependency resolution. In Section~\ref{sec:system}, we show this can be achieved through an automated pipeline. The adversary can then distribute such packages through public repositories (\eg GitHub), \system marketplaces, or collaborative development platforms, as it is common practice~\cite{unity_upm_dependencies_6000.2,unity2020sharing, salza2018developers}, allowing adversaries to increase their reach to victims. 
Developers increasingly adopt third-party packages to streamline development processes and reduce associated costs~\cite{crudu_moldstud_2025_thirdparty_android_libraries}.

We do not assume manipulation of the \systemss core engine, source code, or underlying OS or kernel. Our attack relies only on the standard import/build pipeline processing of \systems, without requiring prior root access, kernel-level manipulation, or binary exploitation of the engine executable.

%% file: Motivation.tex
\section{Motivation}
\label{sec:motivation}

RT3DEs process third-party package contents during routine import and build workflows, including code that executes with editor privileges. Existing RT3DE-specific analyzers and general-purpose security tools primarily examine source code, package contents, or final binaries. However, understanding the security implications of these packages also requires identifying when and how RT3DEs invoke package-supplied code during import and build.

Recent incidents demonstrate that adversaries can abuse the functionality and distribution mechanisms of \systems. For example, the GodLoader malware used Godot as a runtime to distribute malware, reportedly infecting over 17,000 systems~\cite{lakshmanan2024godot_godloader}. Unity has also documented how dependency confusion and untrusted AssetBundles can lead to unintended code execution~\cite{unityUPMDependencyConfusion2021}. While these cases identify individual execution mechanisms, they do not characterize the security implications of callbacks invoked during import and build. In particular, it remains unclear which engine-invoked callbacks allow third-party implementations to execute with editor privileges and whether these execution paths recur across \systems.

In this work, we aim to systematically analyze how \systems process import and build callbacks and expose implicit execution paths, and to understand the attacks they enable. These paths may allow adversaries to trigger malicious logic with minimal developer interaction, leading to consequences including arbitrary code execution, credential theft, and propagation into end-user binaries. In immersive settings such as VR/AR, such attacks can also cause unsafe physical effects, e.g., disorientation or force-feedback misuse.

\subsection{Research Challenges}
Understanding the import/build callback processing of \systems and how they can be exploited through third-party packages requires addressing three main challenges.

\shortsectionBf{C1: Identifying How to Trigger Malicious Code in \systems.} Many prior SSC attacks require developers or automated tooling to perform conventional package adoption or execution steps before the malicious code is triggered.
In practice, the attack may depend on explicitly invoking package functionality, enabling a particular workflow, or responding to a prompt~\cite{ladisa2023sok, sharma2024sbom, koishybayev2022characterizing,deng2025chainfuzz, zheng2024towards,neupane2023beyond, zimmermann2019small, duan2020towards, xu2024dva}. This reliance on explicit activation creates technical and behavioral barriers for adversaries.
Technically, the malicious code must remain stealthy until the interaction occurs~\cite{christodorescu2003static, wang2020you}. Behaviorally, exploitation succeeds only if developers integrate and execute the compromised component~\cite{koishybayev2022characterizing,deng2025chainfuzz}. Thus, these constraints reduce the reliability and persistence of such attacks.

In contrast, a more serious threat arises when package-controlled logic is invoked automatically during routine import or build processing. Identifying such execution points requires understanding how third-party packages traverse heterogeneous \system pipelines and where external logic can enter engine-controlled processing. Some callbacks run automatically but cannot be overridden, while others can be overridden but require explicit invocation. We therefore need to identify callbacks that satisfy both properties and determine which routine workflow causes the engine to invoke each override.
This is challenging because callback interfaces, invocation conditions, and terminology differ across \systems, and engine source code may not be available for analysis.

\system documentation provides useful information about individual callbacks, but does not provide a consistent view of how they participate in import and build processing across \systems. Thus, we need a systematic analysis of these pipelines to characterize recurring package-controlled execution mechanisms across proprietary and open-source \systems.

\shortsectionBf{C2: Payload Materialization and Propagation.}
Automatic execution of package-controlled code during import or build creates security risks within the developer environment. Extending these risks to end users requires the affected project state to persist through serialization, compilation, and packaging into the final application.
This is challenging because project representations, build processing, and runtime execution differ across \systems and target platforms. 
Therefore, the payload must remain compatible with platform signing, application store review, and platform-specific security restrictions (e.g., mobile permission models) to successfully reach end users.
Additionally, the payloads must adapt to each \system’s asset serialization, build process, and runtime behaviors, enabling attacks with both cyber and physical consequences.

\shortsectionBf{C3: Evading Prior Defenses.} The payload has to bypass multiple types of detection tools to remain stealthy. \system-specific tools (e.g., Unity Project Auditor~\cite{unityProjectAuditor}, Unreal static analysis~\cite{unrealStaticAnalysis}, Sonar-GDScript~\cite{sonarGdscript}), Language-specific tools (e.g., SonarQube~\cite{sonarqube}) and general detectors such as Microsoft Defender~\cite{microsoft_defender_individuals}, Meta-detector~\cite{meta_detector_repo} and MobSF~\cite{MobSF_repo} scan for suspicious behavior in the binary. Here, evasion is technically challenging because these defenses operate at different layers and use different heuristics.

%% file: System.tex
\section{Systematic Analysis of RT3DE Pipelines}
\label{sec:analysis}

We perform a systematic analysis to determine which engine-controlled execution points can be influenced by third-party package code and, therefore, exploited by an attacker to trigger malicious behavior during routine \system workflows.
To understand this, we recover RT3DE-invoked callbacks during import and build and construct an Import-Build Pipeline Model (\IBM) for \systems. We use the \IBM to organize the recovered callbacks into pipeline states and identify recurring execution regions where third-party package code may enter engine-controlled import and build processing.

\subsection{Callback Recovery}
\label{subsec:callbacl-recovery}

We introduce two approaches for recovering engine-invoked callbacks: trace-based dynamic callback recovery and source-code-based structural recovery. To support \systems independently of source code availability, we first propose trace-based dynamic callback recovery, which derives \system-invoked callbacks from import and build executions (Algorithm~\ref{alg:atf}).
Specifically, we define an execution trace as the ordered sequence of stack frames captured while the \system processes an import or build event. Each frame identifies an invoked method and its declaring class, from which we derive the corresponding callback signature.
We also propose a source-code-based structural callback recovery (Algorithm~\ref{alg:godot_atf}) that derives import- and build-time callbacks directly from the source code of open-source \systems (\eg Godot).

\input{Algorithm/program_analysis}

Algorithm~\ref{alg:atf} performs trace-based dynamic callback recovery. For a concrete execution $\rho=(\mathit{Context}, \mathit{importedAssets})$, it derives the set of \system-invoked callback signatures exercised during $\rho$.
It takes an execution context ($\mathit{Import/ Build}$) as input and an optional list of assets ($\mathit{importedAssets}$). Here, we supply a comprehensive set of asset types, \eg textures, 3D models, scripts, animations, and trigger import and build events (based on $\mathit{Context}$) to trace internal event handlers, such as factories, post-processors, and serializers. The algorithm first checks the context. If $\mathit{Context}$ is \textsc{Import} and $\mathit{importedAssets}$ is empty (Lines~3--5), it terminates. Otherwise, it instantiates a \texttt{StackTrace()} object (Line~7) to capture all methods invoked by the \system during execution.
It then iterates over each frame \texttt{f} in the trace (Line~8), where a frame denotes one method invocation recorded on the call stack, and extracts the invoked method \texttt{m} (Line~9) and its declaring class \texttt{c} (Line~10), and concatenates them to a signature (e.g., \texttt{AssetPostprocessor.OnPostprocessAllAssets()}; Line~11). It adds each signature to the callback list (Line~12) that is returned after processing all frames (Line~14).

Algorithm~\ref{alg:godot_atf} performs source-code-based structural callback recovery. It takes the source code of the open-source \system as input and returns a list of internal callback signatures. It first extracts all source files from $sourceRoot$ (Line 3). %
For each file, it reads and cleans the source file (Line 5-6) and searches for virtual call sites (Line 7), where the engine provides virtual/overridable methods.
We then filter these candidates using observed import/build executions to retain only virtual call sites that are invoked by the \system engine during the relevant workflow (Line 8).
For every such call, it extracts the invoked method \texttt{m} and its declaring class \texttt{c}, and concatenates them to form a signature and inserts that signature into the Callbacks collection (Line 9-12). After scanning all files, it returns the accumulated callbacks (Line 15).

\input{Algorithm/source_code_analysis_gd}

\subsection{RT3DE Import-Build Pipeline Model}

Callback recovery identifies engine-invoked methods but does not characterize their roles within the import and build workflows. We construct the Import-Build Pipeline Model (\IBM) to associate recovered callbacks with pipeline states and characterize the stages at which the engine invokes externally supplied implementations.

\shortsectionBf{\IBM Derivation.} 
\label{subsubsec:int-state}
By abstracting \system-specific execution traces from Algorithm~\ref{alg:atf} and Algorithm~\ref{alg:godot_atf}, we derive the internal states of import and build pipeline.

Let $\mathcal{E}$ denote the set of analyzed \systems. For each engine $e \in \mathcal{E}$ and execution context $\kappa \in \{\textsc{Import}, \textsc{Build}\}$, let $\mathcal{T}_{e,\kappa} = \{\tau_1,\ldots,\tau_n\}$ denote the set of execution traces collected across runs over diverse asset inputs and pipeline invocations, where each trace $\tau = \langle f_1,\ldots,f_m \rangle$ records the callback signatures returned by Algorithm~\ref{alg:atf} or Algorithm~\ref{alg:godot_atf} in execution order. 
To construct the \IBM, we identify contiguous groups of callback signatures that appear consistently across repeated import/build runs and treat each recurring group as an abstract pipeline state. We assign semantic labels to these states by inspecting their corresponding execution traces.
For import, this yields the state set $\mathcal{P}_{\textsc{Import}} = \{S_{\textit{Parse}}, S_{\textit{Convert}}, S_{\textit{Callbacks}}, S_{\textit{Serialize}}, S_{\textit{Ready}}\}$; for build, it yields $\mathcal{P}_{\textsc{Build}} = \{S_{\textit{PreBuild}}, S_{\textit{Compile}}, S_{\textit{PostBuild}}, S_{\textit{Artifact}}\}$. Each state may invoke multiple internal callbacks during execution; for example, $S_{\textit{Parse}}$ may invoke callbacks $f_1, f_2, \ldots, f_n$, while $S_{\textit{Convert}}$ may invoke subsequent callbacks $f_{n+1}, \ldots, f_m$. %

\begin{figure}[t]
  \centering
  \begin{subfigure}[t]{0.48\columnwidth}
    \centering
    \includegraphics[width=\linewidth]{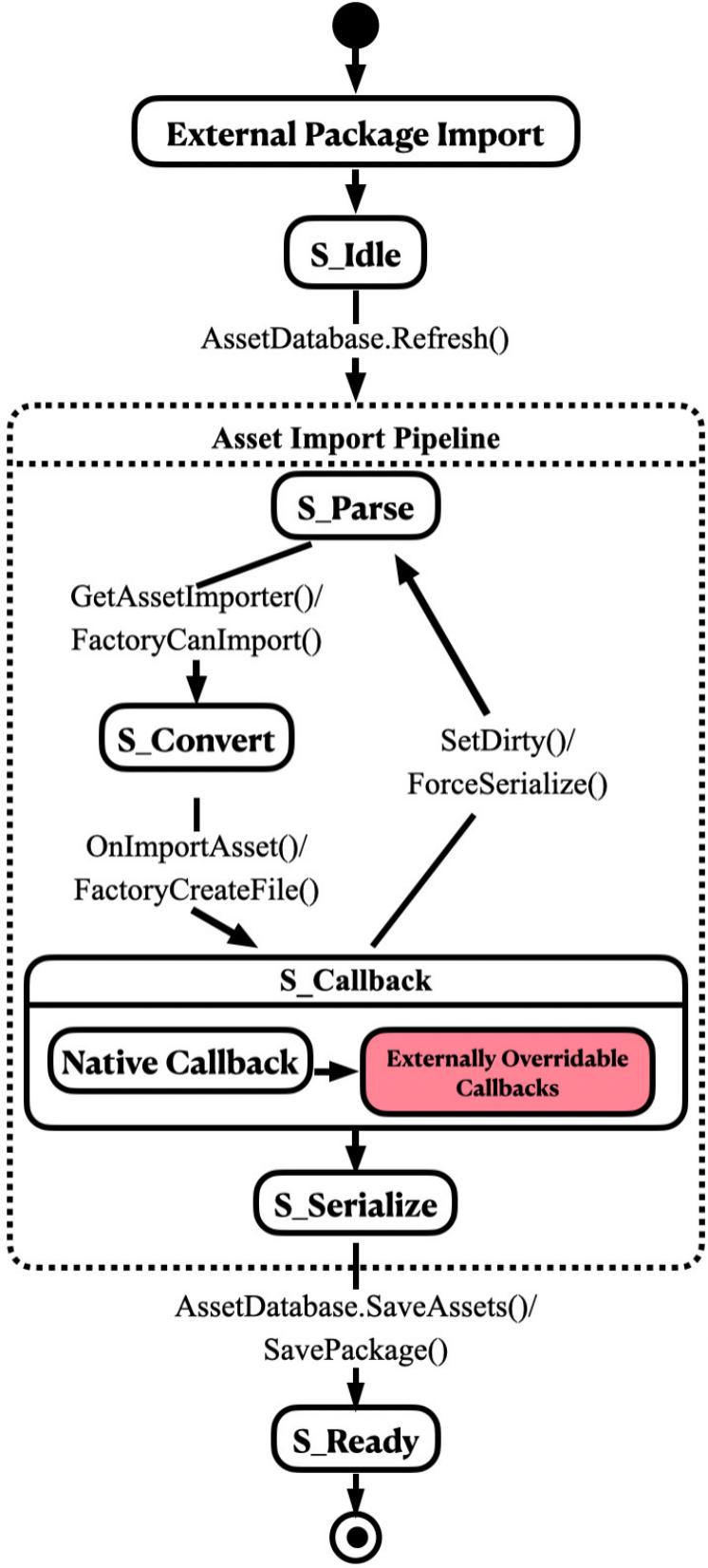}
    \caption{Import Pipeline}
    \label{fig:fsm_a}
  \end{subfigure}
  \hfill
  \begin{subfigure}[t]{0.48\columnwidth}
    \centering
    \includegraphics[width=\linewidth]{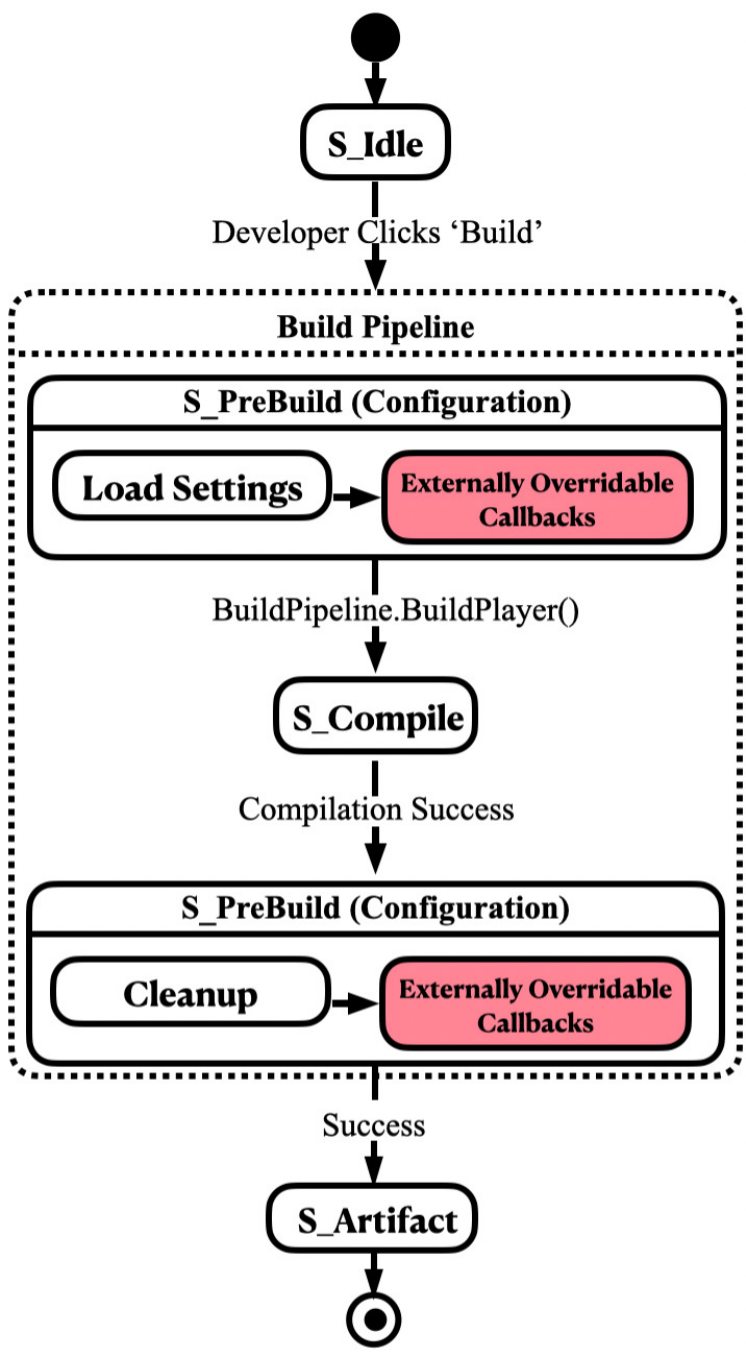}
    \caption{Build Pipeline}
    \label{fig:fsm_b}
  \end{subfigure}

  \caption{Formalization of Import/Build Pipelines in \systems}
  \label{fig:fsm}
\end{figure}

We then define the state abstraction function $\phi_\kappa : f \mapsto S$ to map each observed callback signature $f$ to the abstract state $S \in P_\kappa$ corresponding to the trace region in which $f$ consistently appears.
Intuitively, $\phi_\kappa$ inspects the execution traces and determines whether a callback is observed during parsing, conversion, callback dispatch, serialization, final registration, pre-build setup, compilation, post-build processing, or artifact generation. Thus, the states are derived from recurrent regions in the execution logs, and $\phi_\kappa$ maps each observed callback signature to the state corresponding to the stage of the workflow in which it is executed. Applying $\phi_\kappa$ to a trace $\tau = \langle f_1,\ldots,f_m \rangle$ yields the state sequence $\pi_\tau = \langle \phi_\kappa(f_1), \ldots, \phi_\kappa(f_m) \rangle$, and merging consecutive repetitions yields a canonical state path $\widehat{\pi}_\tau$. The \IBM for engine $e$ under context $\kappa$ is then defined as a finite state machine (FSM) $M_{e,\kappa} = (Q_{e,\kappa}, \delta_{e,\kappa}, q_0)$, where:
\begin{itemize}
\setlength{\itemsep}{0pt}
    \item $Q_{e,\kappa} = \{\, S \mid \exists \tau \in \mathcal{T}_{e,\kappa} \text{ such that } S \in \widehat{\pi}_\tau \,\}$ is the set of states induced by the canonical state paths.
    \item $\delta_{e,\kappa} \subseteq Q_{e,\kappa} \times Q_{e,\kappa}$ is the transition relation, where $(S_i, S_j) \in \delta_{e,\kappa}$ iff there exists some $\tau \in \mathcal{T}_{e,\kappa}$ such that $S_j$ immediately follows $S_i$ in $\widehat{\pi}_\tau$.
    \item $q_0$ is the initial state corresponding to the first state in the canonical state paths for context $\kappa$, i.e., the entry point of the import or build workflow.
\end{itemize}
We apply the above construction to the import and build executions of Unity, UE5, and Godot. Although the concrete callback signatures differ across \systems, the resulting engine-specific FSMs exhibit a common abstract pipeline structure. We therefore summarize this shared structure as the \IBM import and build models shown in Figure~\ref{fig:fsm_a} and Figure~\ref{fig:fsm_b}.

\subsection{Model-Guided Analysis of \textsc{RT3DEs}}
\label{subsec:discovery}

The \IBM exposes how the recovered callbacks are organized across the import and build pipelines and highlights recurring regions where externally supplied logic may enter engine-controlled processing. In particular, the execution traces associated with the \textbf{Custom Callback} state (Figure~\ref{fig:fsm_a} and Figure~\ref{fig:fsm_b}) report \texttt{Running Custom Script}, indicating that this state executes logic supplied outside the engine's built-in processing. We then use Algorithm~\ref{alg:cvsd} to test whether the engine invokes an externally supplied override during routine import or build. Under our threat model, a third-party package can contain attacker-controlled scripts. We therefore analyze callbacks in this state to determine whether such externally supplied implementations can be invoked by the \system during routine import or build processing. %

To perform further analysis on this \textit{Custom Callback}, we try to override these callbacks with custom logic (according to our threat model) as given in Algorithm~\ref{alg:cvsd}. For each candidate callback $f$ (Line~3),  Algorithm~\ref{alg:cvsd} creates an external implementation $f'$ that overrides $f$ with a minimal \texttt{"Hello World"} probe, and then triggers the corresponding import or build workflow (Line~4). If the \system invokes the overridden implementation and the probe is observed in the resulting execution trace, it adds $f$ to the set of externally overridable callbacks (Line~5). Lastly, it returns the callbacks whose external implementations are invoked by the \system during the corresponding import or build workflow (Line~7).

\input{Algorithm/probing}

Applying Algorithm~\ref{alg:cvsd}, we observe that every callback examined in the \textit{Custom Callback} state executes the injected probe during the corresponding import or build pipeline. Combined with the callback recovery in Section~\ref{subsec:callbacl-recovery}, which establishes that these callbacks are engine-invoked during normal pipeline execution, this result shows that \systems expose execution points that are both automatically invoked and externally overridable. 
Here, the \IBM provides the structural context that reveals this recurring form of package-controlled execution within the import and build pipelines.

For completeness, we describe the remaining states of the import and build pipelines in Appendix~\ref{sec:importpipeline} and Appendix~\ref{sec:buildpipeline}.

\subsection{IMP Characterization and Definition}

The \IBM-guided analysis in Section~\ref{subsec:discovery} reveals a recurring form of package-controlled execution in both the import and build pipelines: the \system automatically invokes callbacks whose implementations can be supplied by third-party packages. This extensibility supports legitimate project- and platform-specific customization. However, the same mechanism allows a third-party package to introduce attacker-controlled logic into \system-controlled processing.

From this analysis, we characterize a class of execution points that we call Implicit Overridable Callbacks (\ATFs). An \ATF is distinguished by three properties.
First, \textit{intrinsic invocation} means that the \system invokes the callback as part of routine import or build processing without requiring an additional developer trigger. Second, \textit{external overridability} allows a third-party package to supply its own callback implementation, introducing package-controlled logic into the pipeline. Third, \ATFs execute in a \textit{privileged editor context}, with access to project files and engine APIs.

Architecturally, \ATFs operate through a consistent object-oriented mechanism where the \system exposes methods via built-in base classes that support custom implementations. 
This mechanism allows the \system to invoke both built-in processing and externally supplied logic at engine-controlled execution points. A developer or third-party package can provide an implementation of such a callback, which the \system subsequently invokes as part of its import or build pipeline. The security relevance arises when this extensibility mechanism satisfies the three \ATF properties identified above.

\shortsectionBf{Why do \systems provide \ATFs?} 
\systems process diverse asset formats (e.g., textures, models, and animations) and support multiple target platforms. Their built-in import and build logic cannot anticipate every asset format, project requirement, or target platform. Thus, callbacks allow developers and third-party packages to customize tasks such as asset conversion, build configuration, application signing, and post-build processing. For example, an import callback can convert images from different source formats into a common format as the engine processes the assets. Automatic invocation allows developers to automate these operations, while access to project files, engine APIs, and build artifacts enables their functionality. However, when a third-party package supplies a callback implementation, the engine may invoke it with the same privileges available to legitimate editor scripts.

We classify \ATFs by functionality. Import \ATFs fall into three classes. \textit{Configuration} \ATFs specify supported formats, importer priority, and conversion settings. \textit{Processing} \ATFs convert source assets or customize imported content. \textit{Lifecycle} \ATFs respond to import and reimport events, including batch completion.Build \ATFs also categorize into three classes. \textit{Targeting} \ATFs define platform options and check export eligibility. \textit{Packaging} \ATFs select dependencies, customize build content, or generate artifacts. \textit{Orchestration} \ATFs handle setup, signing, cleanup, and native extension initialization.

\vspace{-1mm}
\begin{tcolorbox}[
  enhanced,
  colback=green!4,
  colframe=green!45!black,
  boxrule=0.5mm,
  arc=2mm,
  left=2mm,
  right=2mm,
  top=.5mm,
  bottom=.5mm,
  title={\small\textbf{Key Takeaway}},
  coltitle=white,
  colbacktitle=green!60!black,
  fonttitle=\bfseries,
  attach boxed title to top left={
    xshift=2mm,
    yshift*=-\tcboxedtitleheight/2
  },
  boxed title style={
    arc=1.5mm,
    boxrule=0pt,
    left=1.5mm,
    right=1.5mm
  }
]
\justifying
\small
\noindent
Our model-based cross-engine analysis reveals a class of callbacks that are automatically invoked during routine import or build processing, externally overridable by third-party packages, and executed in a privileged editor context. We define callbacks satisfying these properties as \ATFs. Their combination creates execution points that an attacker can exploit to introduce malicious logic into routine \system workflows.
\end{tcolorbox}
\vspace{-2mm}

\begin{figure}[t]
  \centering
  \includegraphics[width=\columnwidth]{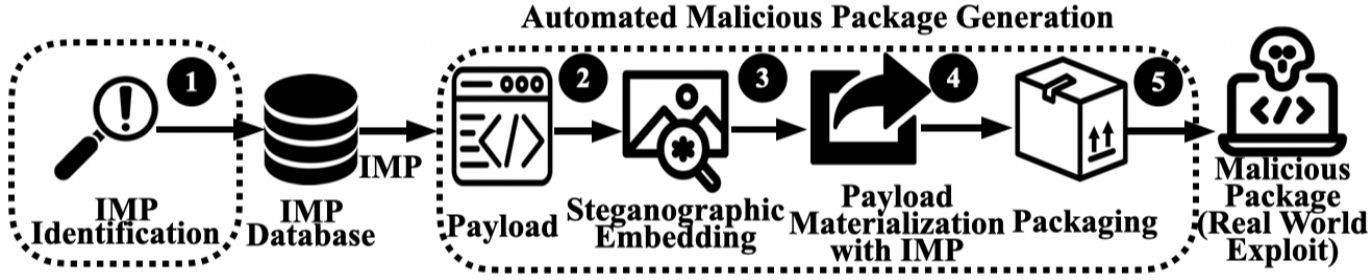}
  \caption{Our proposed Automated Malicious Package Generation (\AEG) for constructing malicious \system packages. 
  }
  \label{fig:sec6}
\end{figure}

%% file: Algorithm/program_analysis.tex
\algnewcommand{\Input}[1]{\Statex \textbf{Input:} #1}
\algnewcommand{\Output}[1]{\Statex \textbf{Output:} #1}

\begin{algorithm}[t!]
\footnotesize
\caption{Trace-based Dynamic Callback Recovery to Extract Internal Callbacks during Import and Build %
}
\label{alg:atf}
\begin{algorithmic}[1]
    \Input{Execution Context ($\mathit{Context}$), Optional Asset List ($\mathit{importedAssets}[]$)}
    \Output{List of Internal Function Calls ($\mathit{Callbacks}[]$)}\vspace{.5mm}

    \Function{Extractor}{$\mathit{Context}, \mathit{importedAssets}[]$}
        
        \If{$\mathit{Context}$ is \textsc{Import}}
            \If{$\mathit{importedAssets}$ is empty}
                \State \Return
            \EndIf
        \EndIf
        
        \State $\mathit{trace} \gets \textbf{new} \ \texttt{StackTrace}()$ \Comment{Initialize stack trace}
        
        \For{frame $f$ in $\mathit{trace}$}
            \State $m \gets f.\texttt{getMethod()}$
            \State $c \gets m.\texttt{getDeclaringType()}$
            \State $\mathit{signature} \gets c.\texttt{getName()} + ''.'' + m.\texttt{getName()}$
            
            \State $\mathit{Callbacks}.\texttt{insert}(\mathit{signature})$
        \EndFor
        
        \State \Return $\mathit{Callbacks}$
    \EndFunction
\end{algorithmic}
\end{algorithm}

%% file: Algorithm/source_code_analysis_gd.tex
\begin{algorithm}[t!]
\footnotesize
\caption{Source-based Structural Callback Recovery to Extract Internal Callbacks during Import and Build}
\label{alg:godot_atf}
\begin{algorithmic}[1]
    \Input{
    Godot Source Root ($\mathit{sourceRoot}$)}
    \Output{List of Internal Function Calls ($\mathit{Callbacks}[]$)}\vspace{.5mm}

    \Function{Extractor}{$\mathit{sourceRoot}$}
        \State $\mathit{Callbacks} \gets [\ ]$
        \State $\mathit{Files} \gets \Call{ScopeFiles}{\mathit{sourceRoot}}$
        \For{file $p$ in $\mathit{Files}$}
            \State $t \gets \Call{ReadText}{p}$
            \State $t \gets \Call{Normalize}{t}$ \Comment{strip comments, unify whitespace}
            \State $\mathit{candidates} \gets \Call{FindVirtualCalls}{t}$
\State $\mathit{trace} \gets \Call{FilterInternalInvocations}{\mathit{candidates}, p}$ %
            \For{call $x$ in $\mathit{trace}$}
                \State $m \gets \Call{GetVirtualName}{x}$
                \State $c \gets \Call{GetEnclosingType}{p,x}$
                \State $\mathit{signature} \gets c + ''.'' + m$
                \State $\mathit{Callbacks}.\texttt{insert}(\mathit{signature})$
            \EndFor
        \EndFor
        \State \Return $\mathit{Callbacks}$
    \EndFunction
\end{algorithmic}
\end{algorithm}

%% file: Algorithm/probing.tex
\begin{algorithm}[t!]
\footnotesize
\caption{Custom Callback State Analysis}
\label{alg:cvsd}
\begin{algorithmic}[1]
\Input{Custom Callback set ($\mathit{Callbacks}[]$), Engine Context ($\mathit{Context}$)}
\Output{Externally overridable callbacks ($\mathit{Overrides}[]$)}

\Function{CallbackAnalysis}{$\mathit{Callbacks}[], \mathit{Context}$}
    \State $\mathit{Overrides} \gets [\ ]$
    \For{each callback $f$ in $\mathit{Callbacks}$}
        \State $f' \gets \texttt{Override}(f,\texttt{Probe("Hello World")})$; 
        $\tau \gets \texttt{TriggerPipeline}(\mathit{Context})$
        \State \textbf{if} $\texttt{ProbeExecuted}(f',\tau)$: $\mathit{Overrides}.\texttt{add}(f)$
    \EndFor
    \State \Return $\mathit{Overrides}$
\EndFunction
\end{algorithmic}
\end{algorithm}

%% file: amg.tex
\section{Automated Malicious Package Generation}
\label{sec:system}

Section~\ref{sec:analysis} establishes the \ATF abstraction through systematic analysis of \system import and build pipelines. We next operationalize this abstraction to identify concrete \ATFs and use them for automated malicious package generation.
To this end, we first identify \ATFs to construct an \textit{\ATF database}.
We next use confirmed \ATFs to construct malicious packages. Figure~\ref{fig:sec6} summarizes these steps.

\AEG comprises five components: \ATF identification, a payload, a benign carrier asset, an \ATF-resident launcher, and a trigger context, as shown in Algorithm~\ref{alg:aeg}.

\subsection{IMP Identification}
\label{subsec:impidentification}

Given a \system and an execution context (import/build), we first recover callbacks invoked by the \system. To this end, we apply the callback recovery approaches introduced in Algorithm~\ref{alg:atf} and Algorithm~\ref{alg:godot_atf} to list candidate callbacks invoked by the \system during the import or build context (Line 2). Together, Algorithms~\ref{alg:atf}-\ref{alg:godot_atf}
recovered approximately 2,300 callbacks across the evaluated engines, forming Set~A.

We then apply the probing procedure in Algorithm~\ref{alg:cvsd} to every recovered callback. For each callback $f$, we create an external implementation $f'$ containing a minimal \texttt{"Hello World"} probe and trigger the corresponding import or build pipeline. If the \system invokes $f'$, we retain $f$ as an externally overridable callback.
Since these callbacks execute in the privileged editor context characterized in Section~\ref{sec:analysis}, callbacks satisfying these properties are confirmed as \ATFs and stored in the \textit{\ATF database}.

Using the resulting \textit{\ATF database}, automated malicious package generation (\AEG) selects a confirmed \ATF for the target execution context and constructs a malicious pre-built package that causes the \system to execute attacker-controlled logic during routine import or build processing.

\input{Algorithm/AEG2}

\subsection{Payload Creation}
We create a payload database that integrates with the \systemss workflow (Line 3).
Our prototype supports three different scripts $\mathit{P_s}$: credential theft, reverse shell, and force feedback available in our repository for desktop, mobile, and VR platforms.
These $\mathit{P_s}$ are script assets designed to persist in the project and execute only after being injected. 
We employ two payload types $\mathit{P_t}$ for attacking the developer machine and the end users: script-based and executable-based. 
 
In script-based payloads, we integrate malicious logic directly into the \systemss native scripting language. To ensure these scripts survive the transition from the development environment to the final end-user application, we structure them to inherit from the \systemss fundamental component classes (\eg \texttt{MonoBehaviour} in Unity or \texttt{AActor} in UE). This inheritance ensures that once the payload is materialized in the project, the \system recognizes it as legitimate. Therefore, during the standard build process, the engine automatically compiles and serializes the payload into the final executable, along with legitimate assets.

In executable-based payloads, we first compile the payload into a binary and encode it in Base64. %
This approach allows the adversary to author malicious scripts in any language, link against native libraries, and reuse proven attack tools rather than re-implementing engine-specific scripts.

\subsection{Steganographic Embedding} %

We conceal the malicious payload $\mathit{P}$ using steganography~\cite{wendzel2025generic}, i.e., embedding secret data within a benign host file without altering its apparent appearance or functionality. 
We note that steganography is not required for \ATF-based execution. We use it as a representative concealment mechanism to evaluate how existing detectors handle malicious content embedded within ordinary assets.
In general, the host may be any media file whose representation supports auxiliary or minimally perturbing embedding, including images or audio. Our implementation uses benign images and audio clips as carriers for the payload $P$. We use benign image files ($\mathit{I_b}$) and evaluate common image-based package artifacts, including PNG/JPEG files, textures, and sprites. We choose images because they are pervasive in \system packages and their pixel data supports bit-level embedding of $\mathit{P}$ with no visible change, bypassing program analyzers and malware detectors that primarily scan for textual code signatures.  We choose audio ($\mathit{A_b}$) because sound effects and music are also common package assets, giving us a second media type for evaluating concealment.

Lines 12-25 of Algorithm~\ref{alg:aeg} present our steganography method. It takes a malicious payload ($P$) and a benign host image ($I_b$) as inputs, and returns a malicious image $\mathit{I_m}$ with the payload $P$. In Line 13, the algorithm converts $P$ into its binary representation.
Next, it iterates over each pixel $p$ in the $I_m$, replacing its least significant bit with the next bit from the binary string until all bits are embedded (Lines 14–17).
We employ LSB substitution because manipulating the lowest-order bit results in imperceptible visual changes that remain undetectable to human observation~\cite{Nolkha2019}. AudioSteganography (Lines 19-25) applies the same LSB substitution to a benign host audio clip ($A_b$), replacing the least significant bit of each sample with the next payload bit until $P$ is fully embedded, and returns the resulting malicious audio file $\mathit{A_m}$ (Line 24).

\subsection{Payload Materialization with IMPs}
\label{subsec:payload_exec} 
We introduce a launcher, $\mathit{L}$, (Line 26-30 in Algorithm~\ref{alg:aeg}) 
that extracts the embedded payload $\mathit{P}$ from the payload $\mathit{I_m}$ or $\mathit{A_m}$, attaches the script to an object $\mathit{O}$ in an \system, and executes it during the given $\mathit{Context}$ (import/build) without requiring developer interaction.
To achieve this, $\mathit{L}$ overrides an \ATF extracted in Section~\ref{subsec:impidentification} based on context and puts the extraction and execution logic inside that \ATF. As a result, the \system invokes $\mathit{L}$ during normal package import and build, causing the malicious payload $\mathit{P}$ to be extracted and executed with \system-level privileges. %

The role of launcher $L$ is to translate the concealed payload into a concrete \system-resident artifact by binding three elements: (1) the selected \ATF, which determines the trigger point; (2) the carrier-derived payload bytes, which determine what is materialized; and (3) the target object ($\mathit{O}$) together with the \systemss runtime conventions, which determine how the materialized payload becomes executable within the project or final application.
For import-time exploitation, the launcher is instantiated during import so that \ATF immediately materializes the payload inside the developer's project state. For build-time exploitation, the launcher is instantiated during build so that the materialized payload persists through serialization, compilation, and packaging, propagating into the end-user binary.

In Line 26 of Algorithm~\ref{alg:aeg}, it receives the payload $\mathit{I_m}$/$\mathit{A_m}$ and the target object $\mathit{O}$, where the payload is attached, as inputs. %
Here, an object is an engine-managed entity, such as a scene node, actor, or game object, that can host a script that executes at runtime and is serialized into the output build.
This attachment ensures the execution of the decoded payload $\mathit{P}$ within the developer \system and end-user platform. 
The algorithm reconstructs the payload $\mathit{P}$ by decoding the least significant bits in $\mathit{I_m}$ or $\mathit{A_m}$ (Line 27).
The launcher materializes the decoded payload by writing it as a script file (e.g., \texttt{Essentials.cs}) into the project directory (Line 27). The asset database is refreshed, so the engine recompiles and registers the newly created payload script \texttt{Essentials.cs} (Line 22). The launcher resolves the runtime type associated with the payload script using reflection, enabling dynamic loading and the resolved payload component is attached to the target object $\mathit{O}$, integrating it into the \systemss execution pipeline (Line 28). 
Lastly, when the \system enters play mode or build mode, the attached payload script executes (Line 29).

\subsection{Packaging} We create a malicious package $\mathit{P_m}$ that bundles the payload image $\mathit{I_m}$, the launcher script $\mathit{L}$, and a collection of benign package contents ($\mathit{C_b}$) to maximize developer adoption (Line 7-10). 
To enhance stealthiness, an adversary may include common \system files such as 3D models, textures, animations, terrain files, documentation, and sample scenes as $\mathit{C_b}$, allowing the package to appear indistinguishable from legitimate third-party packages.

\subsection{Example Output}

\begin{figure}[t]
  \centering
  \includegraphics[width=\columnwidth]{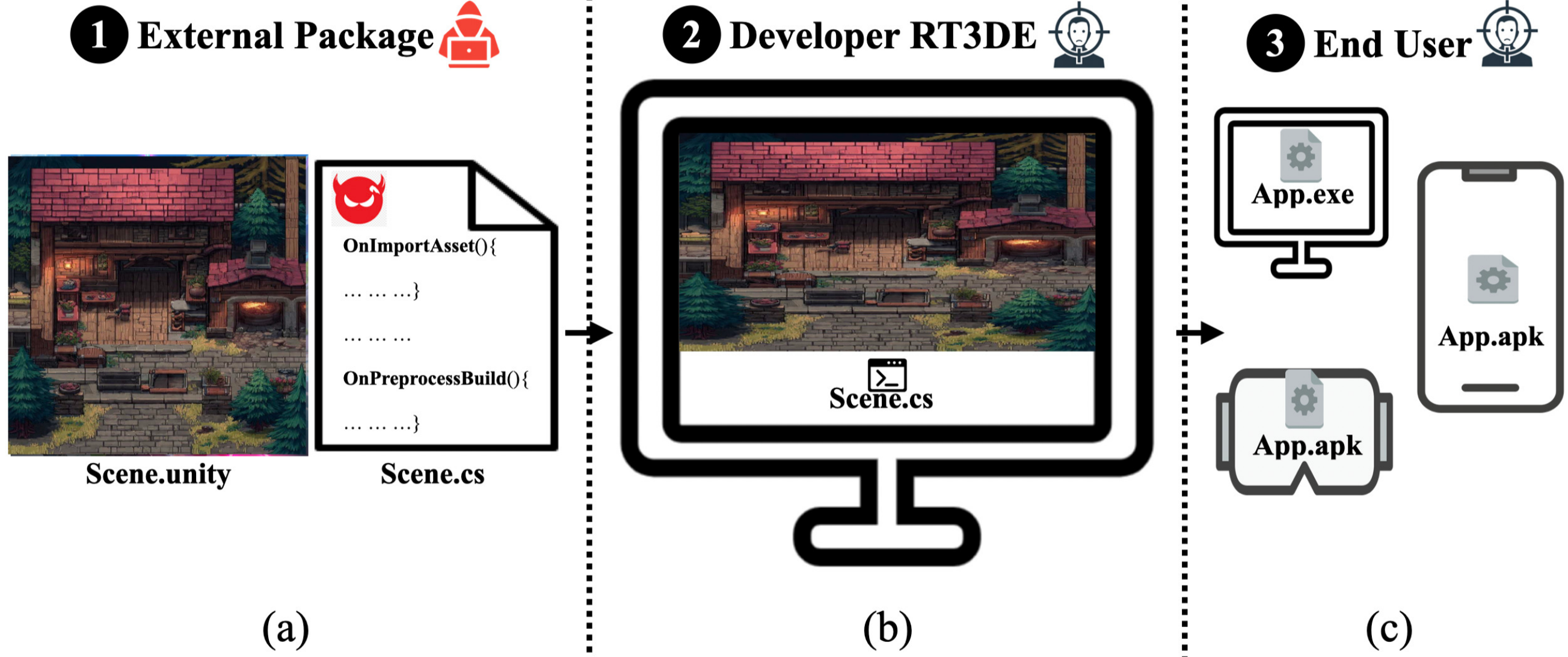}
  \caption{Example output of our methodology.
  (a) \AEG produces a Unity package that includes a scene bundled with a malicious script that executes during import and build. (b) When the developer imports the package, Unity automatically runs the import \ATF and compromises the developer environment (e.g., credential hijack). (c) When the developer builds the project, Unity automatically runs the build \ATF, which injects malicious logic into the final binaries.
  }
  \label{fig:motivating}
\end{figure}

Figure~\ref{fig:motivating} illustrates an example output of our methodology on Unity. After identifying exploitable \ATFs, for instance, OnImportAsset() and OnPreprocessBuild(), and \AEG uses them to construct a malicious pre-built package that can compromise an \system during the package import and build. 

In \circled{1}, the package consists of assets including a Unity scene file (\texttt{Scene.unity}) and an associated script (\texttt{Scene.cs}). The scene represents a 2D environment populated with elements such as levels, trees, sky, user-controlled, and AI-driven characters. The included script, attached to the user-controlled character/animation, facilitates behaviors such as running, jumping, or walking without requiring additional coding effort. However, %
the script also overrides two Unity-specific \ATFs, \texttt{OnImportAsset()}, which is an import-time \ATF that executes automatically when the package is imported, and \texttt{OnPreprocessBuild()}, which is a build-time \ATF that executes automatically when the developer starts building the project. 
An adversary exploits these \ATFs by embedding malicious code (e.g., credential hijacking), as shown in Figure~\ref{fig:motivating}a. 

As a result, importing the package immediately executes the malicious code in the developer’s environment, without any explicit interaction from the developer, through the import-time \ATF (\circled{2}). When the affected developer later builds and distributes the project (\circled{3}), the malicious script becomes part of the final binary through the build-time \ATF, extending the attack to end users.

%% file: Algorithm/AEG2.tex
\begin{algorithm}[t!]
\footnotesize
\caption{Automatic Exploit Generation via IMP Override}
\label{alg:aeg}
\begin{algorithmic}[1]
\Input{Confirmed IMP set ($\mathit{IMPs}[]$), Engine Context ($\mathit{Context}$), Payload Scripts ($P_s$), Payload Type ($\mathit{P_t}$), Benign Image ($I_b$), Benign Audio ($A_b$), Target Object ($O$)}
\Output{Malicious package ($P_m$) ready for distribution}

\Function{AMG}{$\mathit{IMPs}[], \mathit{Context}, P_s, P_t, I_b, A_b, O$}
  \State $P \gets \texttt{PayloadGen}(\mathit{P_s,P_t})$
  \State $I_m \gets \texttt{ImageSteganography}(P, I_b)$
  \State $\mathit{IMP} \gets \mathit{IMPs}[\mathit{Context}]$ \Comment{Select IMP by context (import/build)}
  \State $L \gets \texttt{Launcher}(I_m, O)$
  \For{each asset type $a$ in $\{$textures, models, scenes, scripts$\}$}
    \State $C_b.\texttt{add}(\texttt{SampleAsset}(a))$ \Comment{Build benign cover contents}
  \EndFor
  \State $P_m \gets \texttt{Package}(I_m, L, C_b)$ \Comment{Bundle package}
  \State \Return $P_m$
\EndFunction

\Function{ImageSteganography}{$P, I_b$}
  \State $\mathit{bits} \gets \texttt{BinaryString}(P)$; $I_m \gets \texttt{Copy}(I_b)$
  \For{each pixel $p$ in $I_m$}
    \State $\texttt{LSB}(p) \gets \mathit{bits}[idx\mathit{++}]$ \textbf{ if } $idx < |bits|$ \textbf{ else break}
  \EndFor
  \State \Return $I_m$
\EndFunction

\Function{AudioSteganography}{$P, A_b$}
  \State $\mathit{bits} \gets \texttt{BinaryString}(P)$; $A_m \gets \texttt{Copy}(A_b)$
  \For{each sample $s$ in $A_m$}
    \State $\texttt{LSB}(s) \gets \mathit{bits}[idx\mathit{++}]$ \textbf{ if } $idx < |bits|$ \textbf{ else break}
  \EndFor
  \State \Return $A_m$
\EndFunction

\Function{Launcher $\trianglelefteq$ $\mathit{IMP}$}{$I_m, O$}
  \State $P \gets \texttt{DecodeLSB}(I_m/A_m)$; $\texttt{WriteToDisk}(P, \texttt{Essentials.cs})$
  \State $\texttt{RefreshAssetDB}()$; $\texttt{Attach}(O, \texttt{LoadType}(\texttt{"Essentials"}))$
  \State \texttt{OnPlayMode/OnBuildMode: Execute()}
\EndFunction

\end{algorithmic}
\end{algorithm}

%% file: Evaluation.tex
\section{Evaluation and Impact Assessment}
\label{sec:evaluation}

We evaluate our methodology along three dimensions: the precision and recall of \ATF identification, the effectiveness of existing detection tools against the generated packages, and the security implications of \ATFs for developer environments and end-user systems.

\subsection{Experimental Setup} 
\label{sec:experiment-setup}

\shortsectionBf{Target Platforms.} 
We targeted three most popular \systems, Unity (v6000.0.32f1), UE 5, and Godot (v4.7.2) to demonstrate that our attack generalizes across \systems. We selected these for their large market share (84\%)~\cite{sensortower2025_biggameengines} in both proprietary (Unity and UE) and open-source (Godot) ecosystems.

\shortsectionBf{Testing Environment and Victim Profile.} We use isolated hardware to run the attacker and victim hosts. The attacker runs macOS Sequoia 15.6.1 and Linux, and hosts the command and control used to receive reverse-shell connections and exfiltrate credentials. The victim/developer runs Windows 10 (executing the game engine) and Android (Versions 13-16).

In line with our threat model, we conduct all experiments against developers and end-users: (1) Remote code execution during import/build, compromising the developer's workstation, and (2) Injecting a propagated payload that executes within the compiled application to impact the end user(s).

\input{Table/avdsummary}

\subsection{Validation of IMP Identification}

Our \ATF identification (\circled{1} in \AEG pipeline) approach extracts engine-invoked callbacks from import and build workflows and then checks which of them are externally overridable by third-party package code. 
This provides us with the \ATF database, which is available in Appendix~\ref{sec:importimpgod}.

\shortsectionBf{Ground Truth Extraction.} 
We construct two independently derived sets of callback candidates. Set A contains approximately 2,300 candidates recovered through Algorithms~\ref{alg:atf}--\ref{alg:godot_atf}. To construct our reference set (Set B), two authors independently screened 1,110 callback candidates using the official documentation of Unity, UE, and Godot, supplemented by source code inspection for Godot. Their screening decisions yielded Cohen's $\kappa = 0.90$~\cite{cohen1960coefficient}.

For each reference candidate, we examine whether it is externally overridable and implicitly invoked during import or build processing in the privileged editor context. Documentation and source code inspection confirmed 53 reference \ATFs. For candidates whose properties could not be established through these sources, we applied the probe in Algorithm~\ref{alg:cvsd}, confirming another 35 \ATFs. Although the two sets are independently constructed, they share the same probe-based validation procedure. Ground-truth construction required approximately 160 person-hours across the three engines.

In total, 88 of the 1,110 documented candidates (7.9\%) satisfy the \ATF definition. As shown in Table~\ref{tab:imp_summary}, Unity has 25 import-time and 4 build-time \ATFs, UE has 4 import-time and 2 build-time \ATFs, and Godot has 18 import-time and 35 build-time \ATFs. Among the 47 import-time \ATFs, 20 support configuration, 22 support asset processing, and five handle lifecycle events. Among the 41 build-time \ATFs, 17 support targeting, 16 support packaging, and eight handle orchestration.

\shortsectionBf{Automated \ATF Identification Results.}
Our \ATF identification approach consists of: (1) Dynamic Recovery (Algorithm~\ref{alg:atf} + Algorithm~\ref{alg:cvsd}), which does not depend on source code availability, and therefore is applied to Unity, UE, and Godot. (2) Structural Recovery (Algorithm~\ref{alg:godot_atf} + Algorithm~\ref{alg:cvsd}), which requires access to engine source code and is evaluated on Godot.
Our dynamic recovery achieves 100\% precision and 96.59\% recall, identifying 85/88 \ATFs and not returning any false positives. The dynamic recovery recall is measured against the 88 import and build \ATFs in Set~B.
Our structural recovery approach improves recall to 100\%, correctly identifying all Godot \ATFs and producing no false positives.

Dynamic recovery approach fails to identify three \ATFs (\texttt{entry\_symbol} in \texttt{.gdextension}, \texttt{\_export\_zip(), and \_export\_zip\_patch()}). The \texttt{entry\_symbol} case is missed because it is not exposed as a conventional Godot import/export callback method. Instead, it is the native initialization declared in a \texttt{.gdextension} manifest and is therefore observed only when source-based structural recovery covers the GDExtension loading path. The dynamic approach misses the other two \ATFs because triggering them requires pressing a different button (Export PCK/ZIP) during build time, which is a separate export path from the normal build/export flow. 

None of our approaches, dynamic or structural, produces false positives. This is because our {\ATF identification} filters the candidate callbacks: after identifying engine-invoked callbacks, it attempts to override each candidate with a minimal probe and retains only those callbacks that are actually externally overridable.
For Set~A, callback recovery establishes engine invocation before Algorithm~\ref{alg:cvsd} checks whether the engine invokes an external override.
This step removes non-overridable callbacks and leaves only true positives.

\subsection{Evasion of Detectors} 

We evaluate our attack against multi-level detection methods and explain how and why our malicious packages evade them.

\shortsectionBf{Rationale for Selecting Multi-Level Detectors.} 
We perform our evaluations under two settings: (1) with steganographic embedding (S) of the payload in both image and audio files, and (2) without steganography (S), where the payload is directly embedded as code. 
This allows us to differentiate whether evasion arises from limitations in analyzing non-code assets (steganography) or from the implicit execution semantics introduced by \ATFs.

We evaluate our malicious package $\mathit{P_m}$ against four classes of detection tools listed in Table~\ref{tab:compact_detection}. We select tools that cover four complementary layers of package inspection: engine-specific checks, source-code analysis, malware detection, and steganography tools. First, we test \system-specific analyzers such as Project Auditor for Unity, Unreal Build Tool (UBT) for UE5, and GDScript Toolkit for Godot, as these tools are designed to detect vulnerabilities for their respective \systems. 
Second, we apply language-specific analyzers such as SonarQube for C\#/C++ and the Godot GDScript toolkit to see if conventional static and semantic analysis detects the malicious scripts.
Third, we run malware detectors (Microsoft Defender, MobSF, Meta-Detector) to check whether they flag the final malicious application.
Lastly, we evaluate StegExpose~\cite{boehm2014stegexpose} and zsteg~\cite{zaikin_zsteg} as they are widely used to detect steganographically hidden data in image assets.

\shortsectionBf{Detector Evasion Results.}
Detectors’ performance falls into four classes: detection, delayed detection, warning, and no detection. As shown in Table~\ref{tab:compact_detection}, None of the evaluated tools performs detection for the \ATF overrides responsible for package-controlled execution. Some tools report configuration or code-quality warnings, while one of the antivirus detectors performs delayed detection, as discussed in Appendix~\ref{appendix-evasion}. The results without steganography show that payload concealment alone does not account for the observed detection limitations.

\input{Table/eval2}

Specifically, Project Auditor raises only a low-severity configuration warning and does not identify the \ATF-triggered behavior itself. Similarly, SonarQube focuses on source-level code quality and rule-based checks~\cite{sonarqube}, while UBT and the GDScript toolkit primarily analyze conventional source code and do not model package execution through \system import/build pipelines~\cite{unrealStaticAnalysis,gdscriptToolkit}. Therefore, these tools report syntactic, configuration, or code-quality issues, but they do not recognize the security issues of package-controlled logic executed through \ATFs. Steganography can further reduce the visibility of payload contents during package inspection~\cite{provos2001defending}, but our results without steganography show that this detector limitation also stems from the absence of \ATF-aware analysis.

Platform-level malware detectors exhibit a different limitation. Their detection depends primarily on known signatures, reputation, permissions, and observable application-level behaviors. For example, Microsoft Defender detects known malicious artifacts and can adapt its detection based on behavioral and cloud feedback~\cite{microsoft2025behavioral,microsoft2025feedbackloop}, while tools such as MobSF analyze application binaries and known security patterns~\cite{MobSF_repo}. However, these detectors do not model the earlier \system-specific import and build execution that enables package-controlled behavior to enter the project. 
Overall, the evaluated source-level tools perform no detection for the \ATFs in package-controlled execution, while platform-level detectors assess the resulting artifacts and application behavior.

\subsection{Effect of IMP-based Execution}
\label{subsec:baseline}

We next isolate the contribution of \ATF-based execution by comparing the same package functionality under two triggering mechanisms: (1) a conventional application-script mechanism and (2) an \ATF-based mechanism. This comparison measures the package-specific developer actions required before the supplied logic becomes executable.

In experiment (1), we do not leverage an \ATF to materialize the payload. Instead, we materialize it through a conventional application script (CAS) that implements the \systemss standard runtime scripting mechanism, such as \texttt{Unity MonoBehaviour}, \texttt{Unreal Actor/Blueprint}, or \texttt{Godot Node}. Unlike an \ATF, CAS is not executed as part of package import or build, and therefore, a developer needs to complete three interactions for the attack to be successful. (i) First, the developer needs to select the CAS out of all the scripts in the project. (ii) Second, the developer needs to attach the CAS to a \textit{GameObject} in the project. (iii) Third, the developer needs to trigger the corresponding runtime workflow, such as the Play or Build button. 
Therefore, these interactions require the developer to explicitly integrate the script into the project.

In the second experiment, we use an \ATF to materialize the payload. Here, the developer needs to only press Run/Build, that is required for any \system project development, enabling the attack to succeed with minimal developer interaction.

\input{Table/Attacks_Performed}

\subsection{Impact Evaluation}

We evaluate the consequences enabled by the identified execution paths across the three \systems and multiple target platforms. 
We evaluate all 88 identified \ATFs across the three engines and two media types (image and audio), including 29 in Unity, 6 in UE, and 53 in Godot. For each engine, we evaluate all combinations of its identified \ATFs and the considered attack types. All PoC attacks succeeded with both audio and image carriers. We verify callback invocation during the corresponding import or build workflow and assess the resulting impact on the development environment and the final application binaries. Table~\ref{tab:attacks} summarizes the 12 representative attack scenarios across the three engines.
We conduct all experiments in controlled environments, and we provide additional case-study details in Appendix~\ref{sec:pocgodot}.

\shortsectionBf{A1: Credential theft in Unity.} 
We craft a malicious package that exploits Unity’s import pipeline, affecting both developers and end users. We set up a server on our controlled system and implement its client as \texttt{Server.cs} (Payload $\mathit{P}$) that forwards keystrokes and credentials to our server. We hide the \texttt{Server.cs} into an image \texttt{box\_embedded.jpg} ($\mathit{I_m}$). We also write a launcher script \texttt{Launcher.cs} ($\mathit{L}$) that subclasses \texttt{UnityEditor.}
\texttt{AssetPostprocessor} and implements \texttt{OnPostprocessAllAssets()} (which Unity invokes during import). \texttt{Launcher.cs} contains extraction logic that reconstructs \texttt{Server.cs} and writes it into the project. We bundle \texttt{box\_embedded.jpg}, \texttt{Launcher.cs}, and innocuous contents ($\mathit{C_b}$) into a package \texttt{Sample.unitypackage}. 

We then import the malicious package, and Unity’s import pipeline automatically invokes \texttt{OnPostprocessAllAssets()}, which executes the \texttt{Launcher.cs} decoder. The decoder reconstructs \texttt{Server.cs} from the payload and saves the script in the project folder as \texttt{Essentials.cs}, then attaches the resulting script to an active scene. Thus, executing the game in the editor causes the victim developer machine to forward keystrokes to the adversary server, as shown in Figure~\ref{fig:PoC}. %
To show downstream impact, we also build the compromised project for Windows and execute the resulting binary as an end user on the Windows 10 machine. The deployed application also instantiates and executes the backdoor component, sending keystrokes to the adversary's server.

\input{Table/Disclosure2}

\subsection{Disclosure}
\label{sec:disclosure}

We followed responsible disclosure practices and notified all affected vendors and tool maintainers.
Table~\ref{tab:disc} summarizes the disclosure status, and Appendix~\ref{sec:discres} provides additional details on the responses and mitigation efforts.

%% file: Table/avdsummary.tex
\begin{table}[t]
\setlength{\tabcolsep}{3pt}
\caption{\ATF extraction results across \systems. Each cell reports the total number of true positive \ATFs extracted by our approach. Numbers in parentheses in the header row denote total ground truth \ATFs, while \textcolor{blue}{blue} entries denote false positives identified by our approach and  \textcolor{red}{red} entries denote false negatives missed by our approach}
\label{tab:imp_summary}
\centering
\resizebox{\columnwidth}{!}{
\begin{tabular}{|c|c|c|c|c|c|c|c|c|}
\hline
\multirow{2}{*}{\textbf{Algorithm}} 
& \multicolumn{2}{c|}{\textbf{Unity}} 
& \multicolumn{2}{c|}{\textbf{UE}} 
& \multicolumn{2}{c|}{\textbf{Godot}} 
& \multirow{2}{*}{\textbf{Precision}} 
& \multirow{2}{*}{\textbf{Recall}} \\ \cline{2-7}
& \shortstack{\textbf{Import}\\\textbf{(25)}} 
& \shortstack{\textbf{Export}\\\textbf{(4)}} 
& \shortstack{\textbf{Import}\\\textbf{(4)}} 
& \shortstack{\textbf{Export}\\\textbf{(2)}}  
& \shortstack{\textbf{Import}\\\textbf{(18)}} 
& \shortstack{\textbf{Export}\\\textbf{(35)}}
&  &  \\ \hline

\shortstack{\textbf{Dynamic}\\\textbf{Recovery~\ref{alg:atf}}} 
& 25 & 4 
& 4 & 2
& 18 & 32 \textcolor{red}{(3)}
& 100\% & 96.59\% \\ \hline

\shortstack{\textbf{Structural}\\\textbf{Recovery~\ref{alg:godot_atf}}} 
& - & - 
& - & - 
& 18 %
& 35 %
& 100\% & 100\% \\ \hline
\end{tabular}}
\end{table}

%% file: Table/eval2.tex
\begin{table}[t]
\centering
\footnotesize
\caption{Detector Tools Performance on Detecting Malicious Scripts and Packages with Steganography (S) and without S. %
}
\label{tab:compact_detection}

\begin{tabular}{|p{0.5\linewidth}|c|c|}
\hline
\textbf{Detectors} 
& \shortstack{\textbf{Detection} \\ \textbf{(with S)}} 
& \shortstack{\textbf{Detection} \\ \textbf{(w/o S)}} \\
\hline\hline

\multicolumn{3}{|l|}{\textbf{\system-specific Detectors}} \\
\hline
Project Auditor~\cite{unityProjectAuditor} (Unity) & \warn & \xmark \\ \hline
UBT~\cite{unrealStaticAnalysis} (UE 5)   & \xmark & \xmark \\ \hline
GDScript Toolkit~\cite{gdscriptToolkit} (Godot) & \xmark & \xmark \\ \hline
\hline

\multicolumn{3}{|l|}{\textbf{Language-specific Detectors}} \\
\hline
SonarQube~\cite{sonarqube} (C\#/C++)      & \warn & \warn \\ \hline
GDScript Toolkit~\cite{gdscriptToolkit} (GDScript)        & \xmark & \xmark \\ \hline
\hline

\multicolumn{3}{|l|}{\textbf{Antivirus Detectors}} \\
\hline
Microsoft Defender~\cite{microsoft_defender_individuals} (Windows)    & \(\triangle\) & \(\triangle\) \\ \hline
MobSF~\cite{MobSF_repo} (Mobile and VR)                 & \xmark & \xmark \\ \hline
Meta-detector~\cite{meta_detector_repo} (VR) & \xmark & \xmark \\ \hline

\multicolumn{3}{|l|}{\textbf{Steganography Detectors}} \\
\hline
StegExpose~\cite{boehm2014stegexpose}    & \xmark & - \\ \hline
zsteg~\cite{zaikin_zsteg}               & \xmark & - \\ \hline

\hline

\end{tabular}
\\[3pt]
\footnotesize{
\warn\ indicates that the tool raises low-severity warnings.

\(\triangle\) indicates delayed detection.

\xmark\ indicates that the tool fails to detect the malicious scripts or package.}
\end{table}

%% file: Table/Attacks_Performed.tex
\begin{table}[t]
\setlength{\tabcolsep}{4pt}
\caption{List of PoC Attacks across \systems.}
\label{tab:attacks}
\centering
\resizebox{\columnwidth}{!}{
\begin{tabular}{|c|c|c|c|>{\centering\arraybackslash}p{1.5cm}|>{\centering\arraybackslash}p{1.5cm}|}
\hline
\multirow{2}{*}{\textbf{Engine}} & \multirow{2}{*}{\textbf{Attack ID}} & \multirow{2}{*}{\textbf{Attack Type}} & \multirow{2}{*}{\textbf{Targeted OS}} & \multicolumn{2}{c|}{\textbf{Attack Consequences}} \\ \cline{5-6}
 & & & & \textbf{Cyber} & \textbf{Physical} \\ \hline
\multirow{4}{*}{Unity} & A1 & Credential Theft & Windows & \checkmark & - \\ \cline{2-6}
 & A2 & Reverse Shell & Windows & \checkmark & - \\ \cline{2-6}
 & A3 & Credential Theft & Mobile & \checkmark & - \\ \cline{2-6}
 & A4 & Force Feedback & Windows+VR & - & \checkmark \\ \hline
\multirow{4}{*}{UE 5} & A5 & Credential Theft & Windows & \checkmark & - \\ \cline{2-6}
 & A6 & Reverse Shell & Windows & \checkmark & - \\ \cline{2-6}
 & A7 & Credential Theft & Mobile & \checkmark & - \\ \cline{2-6}
 & A8 & Force Feedback & Windows+VR & - & \checkmark \\ \hline
\multirow{4}{*}{Godot} & A9 & Credential Theft & Windows & \checkmark & - \\ \cline{2-6}
 & A10  & Reverse Shell & Windows & \checkmark & - \\ \cline{2-6}
 & A11 & Credential Theft & Mobile & \checkmark & - \\ \cline{2-6}
 & A12 & Force Feedback & Windows+VR & - & \checkmark \\ \hline
\end{tabular}}
\end{table}

%% file: Table/Disclosure2.tex
\begin{table}[t]
\caption{Disclosure to Vendors.}
\label{tab:disc}
\centering
\resizebox{\columnwidth}{!}{
\begin{tabular}{|p{3.5cm}|c|c|c|c|c|}
\hline
\textbf{\large Vendor} &
\textbf{\large Ack.} &
\textbf{\large Reward} &
\textbf{\large Fixed} &
\textbf{\large Ongoing} &
\textbf{\large No Resp.} \\
\hline

\large Unity & \checkmark & \checkmark & - & - & - \\ \hline
\large UE 5 & \checkmark & - & - & - & - \\ \hline
\large Godot & \checkmark & - & - & - & - \\ \hline
\large Project Auditor & \checkmark & - & - & - & - \\ \hline
\large UBT & \checkmark & - & - & - & - \\ \hline
\large GDScript-Toolkit & \checkmark & - & - & \checkmark & - \\ \hline
\large SonarQube & \checkmark & - & - & \checkmark & - \\ \hline
\large Microsoft Defender & \checkmark & - & - & - & - \\ \hline
\large MobSF & \checkmark & - & - & \checkmark & - \\ \hline

\end{tabular}
}
\end{table}

%% file: miti.tex
\section{Mitigation}
\label{sec:mitigation}

\input{Algorithm/detection}

We propose \mitigation, an \ATF-aware analysis framework to identify security-sensitive capabilities reachable via \ATF overrides in third-party \system packages.
As shown in Algorithm~\ref{alg:impguard}, \mitigation takes as input a package ($Pkg$), an \ATF database ($IMPdb$) derived from our \textit{IMP Identification}, and returns a capability report ($Report$).
It first extracts the set of source scripts from the input package $Pkg$ (Line 2). For each script $s$, it identifies methods whose signatures match known \system-invoked $IMPdb$, restricting analysis to \system-reachable entry points (Line 4-5). For each matched override $m$, it scans the package source code for security-relevant token patterns and API usage associated with suspicious behaviors triggered by \ATF overrides (Line 6-7). If the analysis finds evidence that $m$ exposes one of the monitored \texttt{Capability Classes}, it records the tuple $\langle s, m, c \rangle$ in the evidence report $Report$, where $c$ denotes the detected capability class (Line 8-9). This $Report$ includes the script, the triggering \ATF method, and the suspicious behavior for developer inspection (Line 13).

Here, \mitigation detects the launcher-side materialization and activation exposed through the \ATF override. This design is effective because the attack eventually manifests through an \system-reachable \ATF override that materializes, activates, or propagates the payload.

\shortsectionBf{Capability Classes.}
\mitigation monitors five security-relevant capability classes
$\mathcal{C} = \{\mathcal{C}_{fw}, \mathcal{C}_{ps}, \mathcal{C}_{net}, \mathcal{C}_{dl}, \mathcal{C}_{am}\}$.
$\mathcal{C}_{fw}$ (\emph{file-write}) captures writes to local files, temporary files, or project storage. $\mathcal{C}_{ps}$ (\emph{process-spawn}) captures shell execution, command dispatch, or process creation. $\mathcal{C}_{net}$ (\emph{network}) captures outbound communication through HTTP, sockets, or other networking APIs. $\mathcal{C}_{dl}$ (\emph{dynamic-loading}) captures reflection, runtime type loading, or other mechanisms for activating code not statically declared. $\mathcal{C}_{am}$ (\emph{asset-mutation}) captures modification of project asset state, including operations that import, refresh, register, or rewrite assets.

These classes capture the capabilities observed in our analysis and are not intended to provide a complete taxonomy of malicious package behavior.
Specifically, $\mathcal{C}_{fw}$ and $\mathcal{C}_{dl}$ characterize payload materialization, $\mathcal{C}_{ps}$ and $\mathcal{C}_{net}$ characterize post-compromise execution or communication, and $\mathcal{C}_{am}$ captures \system-specific propagation through the asset pipeline.

\subsection{\mitigation Evaluation}

\mitigation aims to identify security-sensitive capabilities reachable through \ATF overrides, and the associated evidence for developer review. We evaluate \mitigation on two datasets. First, on the 12 malicious packages in our attack database (Table~\ref{tab:attacks}), \mitigation identifies the expected \ATF-reachable capability exposures in all 12. Second, we apply \mitigation to a corpus of 2906 open-source packages collected from public repositories (\eg GitHub), including 1002 Unity, 706 UE5, and 1198 Godot packages.

We collect candidate repositories through GitHub, OpenUPM, Fab, and Godot Asset Library. First, we search GitHub with queries, e.g., \texttt{topic:unity package fork:false archived:false}, \texttt{topic:unreal-engine plugin fork:false archived:false}, \texttt{topic:ue4 plugin fork:false archived:false}, and \texttt{topic:godot plugin fork:false archived:false}. These queries exclude forks and archived repositories. GitHub topic tags do not capture every package a developer might import, we additionally query each engine's dedicated package registry. We search OpenUPM for Unity~\cite{openupm2025registry}, Fab for UE5~\cite{fab_unreal_engine_assets_2025}, and the official Asset Library for Godot~\cite{godot_asset_library_2025}. This initial search returns 3240 repositories. We then validate engine-specific package structures using manifests, such as \texttt{package.json} for Unity, \texttt{.uplugin} for UE5, and \texttt{plugin.cfg} for Godot, together with the corresponding source files. Finally, we remove duplicate repositories using Git-tree hashes. These steps exclude 334 repositories, yielding the final corpus of 2906 packages.

In total, {\mitigation identifies security-sensitive capabilities reachable from \ATFs in 60/2906 packages}, 10 in Unity, 25 in UE5, and 25 in Godot as shown in Table~\ref{tab:impguard_capability_distribution}. We manually examined all 60 flagged packages in $\approx$ 10 person-hours. 

We assigned each flagged package to one class based on the primary functionality of its reported \ATFs. Import-related findings comprised 1 configuration, 18 processing, and 4 lifecycle entries. Build-related findings comprised 0 targeting, 8 packaging, and 29 orchestration entries.

These findings do not imply that the reported packages are malicious or contain confirmed vulnerabilities. \mitigation reports them because security-sensitive capabilities are reachable from automatically invoked \ATF overrides and therefore warrant additional screening under an explicit upstream-tampering assumption.
For example, an adversary or a malicious package owner who obtains upstream supply chain access~\cite{deng2025chainfuzz} to such a package can modify the code or configuration used by an existing override. They could change which command a build callback executes or where an import callback sends data. When a developer imports the affected package or builds the project, the engine invokes the callback, allowing the modified operation to execute with editor privileges. This requires no compromise of the \system core or underlying OS. Therefore, all flagged packages warrant additional security screening. \mitigation reports the corresponding callbacks and capability evidence to support targeted package inspection.

\input{Table/flaggedpackage}

\shortsectionBf{Case Study 1.}
\mitigation flags the package \texttt{com.oculus.unity-integration} across three \ATFs: \texttt{OnPostprocessAllAssets}, \texttt{OnPreprocessBuild}, and \texttt{OnPostprocessBuild}. \mitigation identifies evidence for three capability classes across these \ATFs, namely $\mathcal{C}_{ps}$ (\emph{process-spawn}) via \texttt{Process.Start()}, $\mathcal{C}_{net}$ (\emph{network}) via \texttt{UnityWebRequest.Post()}, and $\mathcal{C}_{fw}$ (\emph{file-write}) via file-system mutation primitives such as \texttt{File.Delete()}.
In this package, these capability classes support editor-side automation tasks, including external tool invocation, network-based account integration, and artifact cleanup to maintain consistent import, deployment, and build outputs.
However, these \ATF-reachable capabilities could be repurposed for host-level command execution, outbound data exfiltration, and project-state manipulation under full editor privileges.

\shortsectionBf{Case Study 2.}
\mitigation flags the Godot package \texttt{RunBeforeBuild} at two matched \ATF overrides, namely \texttt{EditorExportPlugin.\_export\_begin} and \texttt{EditorExportPlugin.\_get\_name}. \mitigation identifies evidence for capability class $\mathcal{C}_{ps}$ (\emph{process-spawn}) in \texttt{\_export\_begin} and \texttt{\_get\_name} where the package invokes \texttt{OS.execute(CONSTANTS.CWD, cmd)} to execute a command during the build pipeline.
Functionally, this behavior is consistent with the package's stated purpose of compiling a Rust component before export. However, the presence of host-command execution inside a privileged \ATF override is a risk.
An adversary (or the package owner) who gains control over parameters such as \texttt{CONSTANTS.CWD} or \texttt{cmd} could repurpose this already-reachable callback to achieve arbitrary command execution.

Both package maintainers responded to our disclosures and indicated that they had not previously recognized the security implications of placing these capabilities in \ATFs. They also reported that they are moving the corresponding functionality outside these \ATFs. We have contacted the maintainers of the remaining packages and are awaiting responses.

%% file: Algorithm/detection.tex
\begin{algorithm}[t!]
\footnotesize
\caption{IMPGuard: \ATF-aware analysis for reporting security-sensitive capabilities in third-party packages 
}
\label{alg:impguard}
\begin{algorithmic}[1]
    \Input{Package ($\mathit{Pkg}$), \ATF database ($\mathit{IMPdb}$)}
    \Output{Evidence report ($\mathit{Report}$)}\vspace{.5mm}
    
    \Function{IMPGuard}{$\mathit{Pkg}, \mathit{IMPdb}$}
        \State $\mathit{Scripts} \gets \Call{ExtractScripts}{\mathit{Pkg}}$
        \State $\mathit{Report} \gets [\ ]$
        \For{each script $s \in \mathit{Scripts}$}
            \State $\mathit{IMPs} \gets \Call{MatchIMPDatabase}{s, \mathit{IMPdb}}$
            \For{each matched override $m \in \mathit{IMPs}$}
                \State $\mathit{Caps} \gets \Call{DetectIMPCapabilities}{m, s}$
                \For{each capability class $c \in \mathit{Caps}$}
                    \State $\mathit{Report}.\texttt{insert}(\langle s,\, m,\, c \rangle)$
                \EndFor
            \EndFor
        \EndFor
        \State \Return $\mathit{Report}$
    \EndFunction
\end{algorithmic}
\end{algorithm}

%% file: Table/flaggedpackage.tex
\begin{table}[t]
\setlength{\tabcolsep}{10pt}
\renewcommand{\arraystretch}{1.1}
\caption{\mitigation-flagged candidate packages grouped by detected capability class.}
\label{tab:impguard_capability_distribution}
\centering
{
\resizebox{\columnwidth}{!}{
\begin{threeparttable}
\begin{tabular}{|c|c|c|}
\hline
\textbf{Capability class} & \textbf{Flagged} & \shortstack{\textbf{Engine split}\\[-0.5ex] \textbf{(Unity / UE5 / Godot)}} \\ \hline

$C_{fw}$ (\textit{file-write}) 
& 47/60 
& 10 / 25 / 12 \\ \hline

$C_{ps}$ (\textit{process-spawn}) 
& 32/60 
& 3 / 25 / 4 \\ \hline

$C_{net}$ (\textit{network}) 
& 32/60 
& 4 / 25 / 3 \\ \hline

$C_{dl}$ (\textit{dynamic-loading}) 
& 35/60 
& 6 / 25 / 4 \\ \hline

$C_{am}$ (\textit{asset-mutation}) 
& 54/60 
& 10 / 19 / 25 \\ \hline

\end{tabular}
\end{threeparttable}}
}
\end{table}

%% file: Discussion.tex
\section{Discussion and Limitations}
\label{sec:discussion}

\shortsectionBf{Malicious Package and Application Distribution.}
Our evaluation shows that attacker-controlled logic materialized into a compromised \system project can persist through packaging and become part of the final application artifact. Platform signing does not remove such logic because it attests to artifact integrity rather than its benignness. Similarly, 8/12 of our PoCs require no additional runtime permissions, while the remaining cases rely on device functionality already available to the corresponding application.

We have not conducted an experimental evaluation of attack success against the internal vetting processes of official \system marketplaces (\eg Unity Asset Store, Unreal Fab), as access to these proprietary review pipelines was not granted to us after our disclosure. While this prevents the measurement of marketplace vetting, we show that rule-based or source-code-level reviews have limited success. Prior work also shows that marketplace vetting can miss harmful applications or trigger-dependent malicious behavior~\cite{chen2015massvet,oltrogge2021eve,shen2022malicious,fratantonio2016triggerscope}.  Additionally, our threat model does not depend on attackers publishing packages only on official marketplaces, as developers import third-party packages from community-maintained repositories such as GitHub~\cite{unity2020sharing,lanters_awesome_unity_packages,unitycommunity2025awesome}.

\shortsectionBf{Generality of the Attack.} 
Our findings across Unity, UE, and Godot suggest that other \systems supporting externally overridable callbacks during import and build may expose similar execution paths.
Therefore, applying our methodology to another \system requires engine-specific support for exercising import/build executions, recovering candidate callbacks, and implementing the corresponding package logic. After the initial Unity prototype, extending the methodology to UE and Godot required less than 16 person-hours per engine. Our experiments use controlled projects to isolate \ATF behavior, while full-scale games may introduce additional interactions among packages and custom build steps.

\shortsectionBf{Concealment Scope.}
Our evaluation focuses on execution through \ATFs and uses images and audio as representative carriers. Future work could examine whether geometry, animation data, or asset metadata can also carry concealed payloads through import and build workflows.

\shortsectionBf{\mitigation Completeness.}
\mitigation operates over the  \ATF database extracted by our \ATF Identification and therefore inherits its coverage limitations. Specifically, while an attack requires only a single exploitable \ATF to succeed, defense requires comprehensive coverage of all \ATFs in the import and build pipelines. For open-source \systems such as Godot, we partially mitigate this by combining trace-based (Algorithm~\ref{alg:atf}) and source-code-based (Algorithm~\ref{alg:godot_atf}) recovery. However, they still do not provide completeness guarantees. 

\shortsectionBf{Mitigations and Responsibilities.} \mitigation supports package vetting but does not resolve the underlying architectural issue. Engine vendors could require authorization before new or updated third-party callbacks run, restrict their privileges, or isolate them from the editor process. However, such controls must preserve legitimate \ATF uses, such as asset processing, build setup, and signing, without breaking workflows or causing approval fatigue. Since game developers often face limited time, money, and security expertise~\cite{klostermeyer2024skipping}, vetting responsibility should not rest on them alone. Engine vendors could integrate \mitigation to check packages before callbacks execute, marketplaces could screen submissions and updates, maintainers could minimize and document sensitive IMP operations, and developers could review reported capabilities.

%% file: related.tex
\section{Related Work}
\label{sec:related}

\shortsectionBf{Software Supply Chain Attacks across Platforms.} 
SSC attacks have been studied across mobile, XR, and PC ecosystems, exploiting vulnerabilities at different stages of software distribution and deployment. In the mobile domain, prior work has documented poisoned development tools and firmware-level compromises~\cite{article12}, malicious Android SDK injections~\cite{wang2023union}, and large-scale data exfiltration~\cite{cordey2023software}. XR platforms face emerging threats where side-loaded malware enables Man-in-the-Room attacks~\cite{article11}, third-party UI script injection~\cite{308122}, spatial/sensor side channels~\cite{291138}, or manipulation of sensor inputs and physical interactions~\cite{acheampong2025cybersecurity,dastgerdy2024virtual}. Similarly, PC ecosystems have been impacted by compromised updates and dependencies, including the SolarWinds Orion backdoor~\cite{unknown}, the 3CX installer compromise~\cite{google2023_3cx}, and large-scale typo-squatting campaigns on npm and PyPI~\cite{muir2024_MUT8694}.

In contrast, similar to FSM recovery for blind-trust flaws~\cite{dong2026taveren}, we reconstruct import/build pipelines across multiple RT3DEs to derive IMPs from engine-invoked, overridable callbacks.

\shortsectionBf{Implicit Execution in Development Pipelines.}
Prior SSC research has studied malicious dependencies, compromised updates, and code execution during package installation and build processes~\cite{duan2020towards,zimmermann2019small,ladisa2023sok}. Package hijacking targets existing trusted packages, while installation scripts can introduce implicit execution during package adoption~\cite{zahan2022weak}. In the \systems we study, a newly imported package can introduce callback implementations that the engine invokes during routine asset import and project build without compromising an existing dependency or manipulating dependency resolution. Our work systematically analyzes these engine-controlled execution points and characterizes the callback properties that enable package-controlled execution with editor privileges.

\shortsectionBf{Third-Party Extension Models.}
Browser extensions use permissions to regulate access to browser APIs and hosts~\cite{carlini2012evaluation,chrome_extension_permissions}, while voice assistant platforms expose third-party skill ecosystems where malicious extensions with default permissions can abuse platform-managed device operations to eavesdrop on states or disrupt services~\cite{ozmen2025seeing}. VS Code supports event-driven extension activation and executes extensions in a separate host process that retains VS Code's permissions~\cite{lin2024untrustide,vscode_extension_runtime_security}. Similarly, \systems support third-party extensions that execute within the development environment. However, \system packages also participate in engine-controlled asset processing and application generation. Our work examines the callback interfaces associated with these workflows and identifies those that allow third-party implementations to execute automatically with editor privileges.

\shortsectionBf{Recent \system-Specific Attacks.}
Recent incidents and security studies have identified several mechanisms for executing malicious code in \system ecosystems. GodLoader used Godot as a runtime for malware distribution~\cite{lakshmanan2024godot_godloader}, while the \texttt{unreal-engine-material-editor} package was identified as a malicious npm package~\cite{snykUnrealEngineMaterialEditor2025}. IncludeSecurity showed that crafted Unity \texttt{GameObject}s and AssetBundles can invoke dangerous methods through UnityEvents, AnimationEvents, or visual scripting~\cite{includesecurityUnityGameObjects2021}, and Unity has discussed UPM dependency-confusion and untrusted AssetBundle risks~\cite{unityUPMDependencyConfusion2021}. These works identify individual, primarily Unity- or mechanism-specific attacks. In contrast, we systematically reconstruct import and build processing across multiple \systems and derive the recurring \ATF abstraction from engine-invoked, externally overridable callbacks.

%% file: conclusion.tex
\section{Conclusions}

We present a systematic analysis of \system import and build pipelines to understand where third-party package code can enter engine-controlled processing. Our analysis reveals and characterizes \ATFs as callbacks that are automatically invoked during routine import or build processing, externally overridable by third-party packages, and executed in a privileged editor context. 
We next develop automated \ATF identification and AMG to identify concrete \ATFs and demonstrate how package-controlled logic can execute through them across Unity, UE, and Godot. Our evaluation shows that existing detectors do not capture \ATF-based execution semantics, including when payload concealment is removed. Finally, we propose \mitigation, which reports security-sensitive capabilities reachable through \ATF overrides in third-party packages, and our coordinated disclosures resulted in vendor and maintainer acknowledgments and mitigation efforts.

%% file: openscience.tex
\section*{Open Science}

Our research artifacts are permanently available at \url{https://zenodo.org/records/25106982}. The IBM and Program Analysis directories contain the pipeline model construction, callback recovery, and validation implementations. The IMPGuard directory provides our IMP-aware capability-analysis tool and associated datasets.

To prevent potential misuse, we preserve the operational PoC attacks and malicious payloads separately at \url{https://zenodo.org/records/25107405}, with access restricted to authorized research and artifact evaluation purposes.

\section*{Acknowledgements}
We would like to thank Harun Oz for his feedback on the earlier version of this paper.

%% file: Appendix.tex
\appendix

\section{Detailed RT3DE Workflow}
\label{sec:workflow}

\begin{figure}[t]
  \centering
  \includegraphics[width=.8\columnwidth]{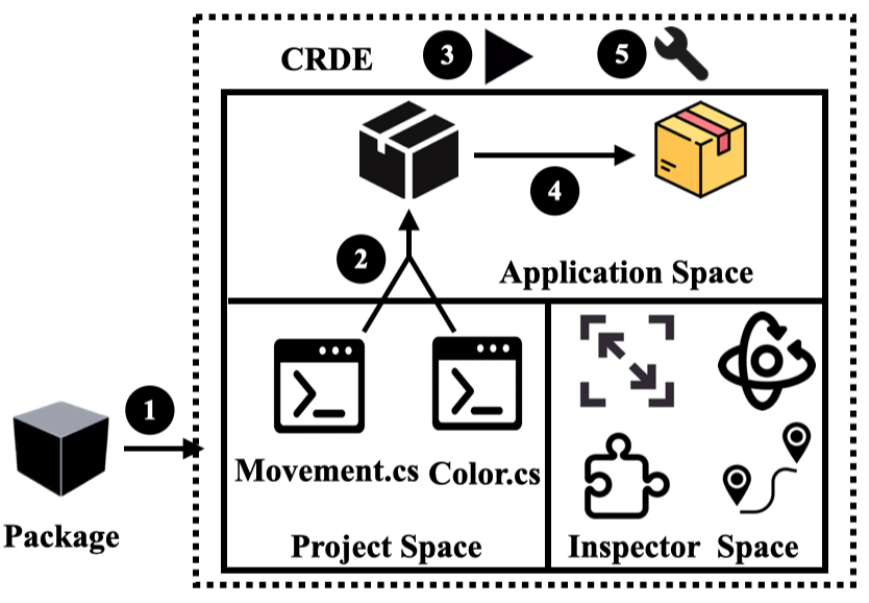}
  \caption{General Functionality of a Typical \system
  }
  \label{fig:functionality}
\end{figure}

Figure~\ref{fig:functionality} illustrates the general functionality of a modern \system, which is organized into three core spaces: Project, Application, and Inspector. The project space manages assets such as 3D models, scripts, and textures. The application space represents serialized application objects that ultimately form the executable and reach end users, mirroring the runtime view. The inspector space provides configuration interfaces for transforming objects and assigning behavioral properties.

As shown in \circled{1}, developers import third-party pre-built packages into the \system to accelerate development. During import, the pipeline invokes mandatory callbacks to parse metadata, convert external asset formats into \system-specific representations, and register extracted files (e.g., \texttt{Movement.cs} and \texttt{Color.cs}) in the project space. The black cube in the application space denotes a default static object, which developers can transform via the inspector. To introduce behavior, scripts are attached to objects (\circled{2}), binding code execution to the object’s lifecycle. When the developer enters play mode (\circled{3}), the \system executes the attached scripts, resulting in observable runtime behavior (\circled{4}). Finally, when building the project (\circled{5}), the build pipeline executes mandatory engine-invoked callbacks to compile source code, serialize bound assets, and package the artifacts into a deployable binary, ensuring all objects and behaviors are propagated into the final application.

\shortsectionBf{Script Handling of RT3DE.} 
In \systems, a script refers to a developer-defined program that specifies the logic, behavior, or automation within the development environment or the final application. Scripts act as the primary mechanism for extending engine functionality beyond its graphical interface, allowing developers to define dynamic interactions, automate editor tasks, and customize runtime behaviors through supported language in an \system.

\shortsectionEmph{Types of Scripts.} \systems have two classes of scripts: editor and application scripts. Editor scripts extend the development environment, but do not alter the compiled build product. They automate workflows such as systematic renaming of objects and enforcing project directory structures.  %
Application scripts define runtime behavior and directly shape the compiled build product. %
They implement mechanics such as character control, physics interactions, and in-game logic modification.

\shortsectionEmph{Consistent Script Handling Behavior.} \systems exhibit a consistent approach to script handling. Application scripts within the \emph{Project Space} (Figure~\ref{fig:functionality}) take effect only when explicitly attached to an object in the application scene, as the attachment binds the script’s logic to the object’s lifecycle and runtime behavior. In contrast, editor scripts extend the development environment itself. In \systems such as Unity and Unreal Engine, editor scripts do not require attachment; simply placing them in the \emph{Project Space} is sufficient for them to execute editor-level tasks such as asset management, automation, or scene processing. Godot, however, adopts a more restrictive model as its editor scripts must be explicitly attached to scene nodes or objects within the application space to take effect. 

\section{RT3DE Import Pipeline}
\label{sec:importpipeline}
\textit{\texttt{S\_Parse}.} Upon detecting a new file, the \system enters the Parse state to identify file types and metadata via header analysis. This analytical step precludes exploitation, as it processes static data without providing external overridability.

\textit{\texttt{S\_Convert}.} The \system invokes internal routines to transform raw assets into native in-memory representations (e.g., parsing models/scenes into meshes). As the process executes only hardcoded logic and exposes no user-overridable callbacks, it does not permit exploitation.

\textit{\texttt{S\_Serialize}.} 
Once the callbacks have finished execution, the final processed data is serialized. The engine writes the internal representation to its cache or library database (e.g., the project folder in Unity). This phase precludes exploitation, as it executes internal serialization routines without exposing user-overridable callbacks.

\textit{\texttt{S\_Ready}.} The asset is registered in the project’s asset database and becomes visible in the \systemss content browser.

\section{RT3DE Build Pipeline}
\label{sec:buildpipeline}
\textit{\texttt{S\_Compile}.} In this state, the \system invokes internal native toolchains (e.g., IL2CPP, UnrealBuildTool, MSBuild) to compile source code and serialized assets into executable binaries. As this phase executes only hardcoded compilation and linking steps, it does not expose user-overridable callbacks.
\textit{\texttt{S\_Artifact}.} The pipeline concludes at this state, which signifies the materialization of the final distributable package (e.g., \texttt{.exe}, \texttt{.apk}, or \texttt{.pck}) on the developer file system.

\section{PoC Attack Case Studies}
\label{sec:pocgodot}

\begin{figure*}[t!]
\center
\includegraphics[width=\textwidth]{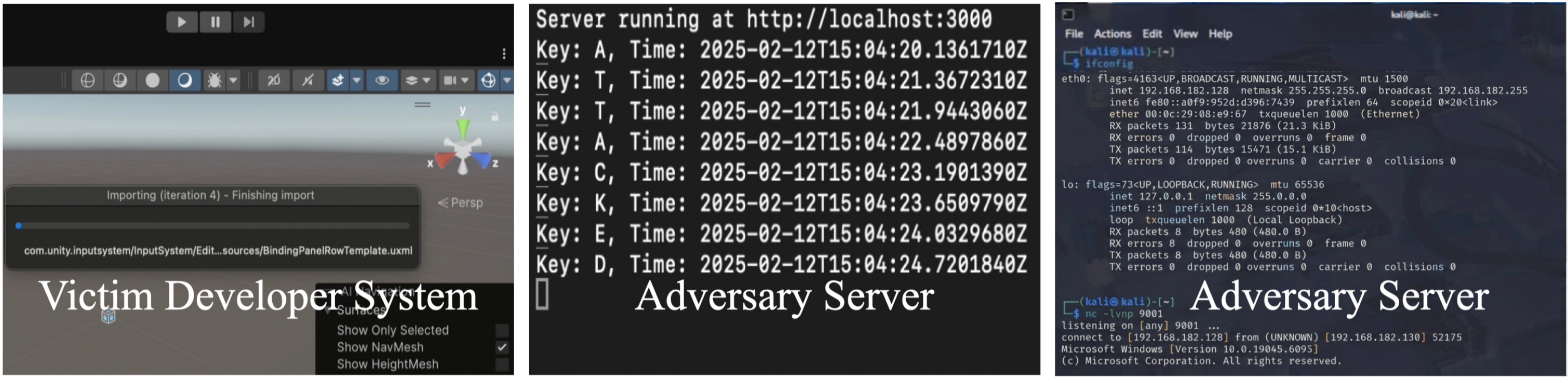}
\caption{Illustration of case studies A1 and A2. In case~A1, the payload transmits keystrokes to the adversary's server in real time. In case~A2, the payload establishes an interactive remote shell on the developer's machine. The victim developer imports the malicious package in the Unity Editor (left), triggering the attacker's \ATF-based launcher, which extracts and executes the embedded PoCs. Once executed, $P$ connects to the adversary’s server: in A1, the server receives keystrokes in real time (middle), demonstrating zero-interaction credential theft during development. In A2, the payload $P$ establishes an interactive remote shell on the victim machine (right). %
}
  \label{fig:PoC}
\end{figure*}

\shortsectionBf{A2: Arbitrary binary execution attack.}
This case study examines another PoC attack that allows any malicious binary to be imported and executed on the victim system. By using Base64 encoding, a textual representation of any file's bytes can be embedded via steganography, and then extracted and saved to disk with no loss of data. If that file is a portable binary application, the extracted and saved bytes can then be executed as a child process of the Unity application.
To demonstrate this attack, we precompile a reverse shell binary (payload $\mathit{P}$) written in C and embed it into the carrier image $\mathit{I_m}$. The launcher ($\mathit{L}$), delivered through the malicious package, extracts $\mathit{P}$ upon import, writes it to disk, and invokes it as a subprocess. As soon as $\mathit{P}$ executes, it connects back to our listening server, granting a remote shell on the victim machine and enabling full post-exploitation activity as shown in Figure~\ref{fig:PoC}. %

\shortsectionBf{A4: Force-feedback attack on a gaming steering wheel in Unity.}
In this case study, we examine a PoC attack that weaponizes the force-feedback functionality of a gaming steering wheel (Logitech G923~\cite{logitechG923}) in Windows games and AR/VR simulations. The attack propagates into the final binary during the build process, where a build-time \ATF serializes the malicious logic into the distributed application, ensuring execution on end-user devices. Gaming steering wheels generate force feedback via motors that simulate driving physics, and sudden, uncontrolled torque can cause physical harm. For example, some off-the-shelf wheels can produce up to 32 Nm of torque~\cite{VNM-DDXtreme-2025}, sufficient to cause sprains or soft-tissue injury and, under unfavorable conditions, more severe harm. %
This case study demonstrates that exploiting SSC vulnerabilities can lead to physical harm affecting both developers (e.g., during build or testing) and end users. %

\shortsectionBf{A12: Force-feedback attack on a gaming steering wheel in Godot.} We next reproduce the force-feedback attack within the Godot engine with the same gaming steering wheel mentioned in \textit{A4}, which introduces a key difference in execution compared to Unity. While steganography can again be used to conceal the force-feedback payload script ($\mathit{P}$), a standard Godot package normally requires the user to manually attach the launcher script ($\mathit{L}$) to a scene node, preventing fully automatic execution. To achieve a zero-interaction attack, we instead deliver the payload through a Godot extension (GDExtension) written in native code. A GDExtension includes an entry symbol, which is an initialization function (e.g., \texttt{gdextension\_init()}) that acts as an \ATF that Godot automatically invokes, allowing attacker logic inside this entry function to execute without any developer action. By embedding both the extraction and force-feedback routines within this entry point in $\mathit{L}$, the attack bypasses the manual attachment requirement and compromises the user as soon as the extension is imported. %

\section{Ethics Considerations} 
\label{sec:discres}

We conduct all experiments and PoC attacks in a controlled, isolated testbed to ensure that no real users, systems, or production environments are affected. We do not release or distribute any malicious packages, and all payloads remain confined to our research environment. We follow responsible disclosure practices by notifying the affected vendors; all vendors acknowledge our findings, and some (including GDScript-Toolkit and SonarQube) initiated mitigation efforts based on our reports, as detailed in Section~\ref{sec:disclosure}. %

\shortsectionBf{Unity.} %
We reported the vulnerability to Unity Technologies 
through their Bugcrowd bug bounty program. Unity acknowledged our report and awarded reputation points as confirmation. We are actively collaborating with the Unity security team to support the development and validation of defenses informed by our findings.

\shortsectionBf{Unreal Engine 5.} We submitted the report through Epic Games’ HackerOne bug bounty program. 
Epic Games acknowledged it 
and discussed the issue internally with their security and development teams. 
They confirmed that third-party packages inherently have the capability to execute arbitrary code and stated that this behavior is part of the UE third-party package architecture.

\shortsectionBf{Godot.} %
The Godot Security Team acknowledged our report, 
and began assessing the potential impact.

\input{Table/alg1_unity}
\input{Table/alg1_ue}

\input{Table/alg1_gd}

\shortsectionBf{GDScript-Toolkit.} We disclosed the issue 
and the maintainers acknowledged it on the same day and started to fix the issue. %
We are assisting the maintainers to implement the fix. 

\shortsectionBf{SonarQube.} We reported the issue and received acknowledgment. The maintainers confirmed that the identified pattern relates to their existing Unicode-handling rule and stated that they will add Unity-specific editor workflows in their rule design. 

\shortsectionBf{MobSF.} 
We reported the issue 
and the maintainers acknowledged it on the same day and initiated an in-depth review (ongoing). 

\shortsectionBf{Microsoft Defender.} We reported the issue to the Microsoft Security Team and they responded that the reported case falls outside the scope of their detection system.

\shortsectionBf{Project Auditor and UBT.}
We reported issues to Unity’s Project Auditor and to UBT. Both teams responded promptly and requested that the findings be submitted through their respective bug bounty programs (Unity’s Bugcrowd program and Epic Games’ HackerOne program), which we had already completed.

\section{Extracted IMPs}
\label{sec:importimpgod}

Our callback recovery with Algorithm~\ref{alg:atf} discovers \ATFs as provided in Table~\ref{tab:UNITY_IMPs}, \ref{tab:UE_IMPs}, \ref{tab:GODOT_IMPs}. Our callback recovery with Algorithm~\ref{alg:godot_atf} discovers \ATFs as provided in Table~\ref{tab:GODOT_IMPs_2}.

\input{Table/arg2_gd}

\section{Detailed Detection Tool Evasion Results}
\label{appendix-evasion}

The Project Auditor indicates a minor warning when an image’s Read/Write Enabled flag is set. %
However, it fails to detect anything in the case of without steganographic embedding $P_m$. Although steganography introduces one additional low-severity warning compared to the non-steganographic variant, it still improves stealth against manual package review because the payload is hidden in visually benign assets rather than exposed as source code~\cite{provos2001defending}. An attacker can evade this check by exploiting a Time-of-Check to Time-of-Use (TOCTOU) gap inherent to import-time execution.
Specifically, the attacker can distribute the payload image ($\mathit{I_m}$) or audio ($\mathit{I_a}$) with the Read/Write flag disabled, ensuring the package passes the initial static scan (Time-of-Check). Since our attack executes within the dynamic import/build pipeline, our \texttt{Launcher} script can override the \ATF to transiently enable the flag, extract the payload, and immediately revert it to false within a single atomic execution frame (Time-of-Use). 
We implement this strategy and confirmed that the Project Auditor does not raise any flags with the TOCTOU advancement to our attack.
We note that this strategy is a systematic advantage of the \ATF methodology, as the attack logic executes during the state transition, it can perform privileged operations that are effectively invisible to tools that only scan the project in its final, resting state.

SonarQube reports only a suggestion, which is to move the \texttt{Launcher} type into a named namespace, and it does not flag the launcher’s behavior of extracting and materializing a script from an image/audio. This is because SonarQube applies rule-based code-quality checks~\cite{sonarqube} and lacks analysis for unseen attacks that originate from non-code artifacts. 
To fix the warning, an attacker can move the \texttt{Launcher} type into a named namespace (instead of leaving it in the global namespace). After applying this small organizational change, SonarQube no longer reports any issues.

We generate a reverse-shell payload ($\mathit{P}$) via Meterpreter to test against Microsoft Defender. Defender immediately detects and blocks each variant as it triggers known signature and behavioral rules (e.g., AMSI scanning)~\cite{microsoft2025behavioral}. In our second attempt, we compile a custom reverse-shell payload ($\mathit{P}$), which bypasses Defender initially because it carries no prior reputation, contains no known signature, and does not immediately exhibit behavior that triggers heuristics. 
After approximately five to six repeated write-and-execute delivery attempts, Defender begins blocking which is delayed detection. 
This shift occurs likely because Defender’s behavioral monitoring and cloud-based feedback loop collect metadata from the write-execute pattern and network callbacks, correlate the artifact with prior observations, and then dynamically update its signatures~\cite{microsoft2025feedbackloop}. 
Here, an adversary can still cause harm during the window of repeated executions before detection. Moreover, an attacker can generate multiple distinct payloads, allowing them to rotate malicious logic such that when one variant is detected, another previously unseen payload can continue operating.

UBT integrates C++ static analyzers (e.g., Clang, PVS-Studio) but inspects only source code, with no visibility into asset import state or runtime-generated scripts~\cite{unrealStaticAnalysis}, while the godot-gdscript-toolkit similarly limits analysis to GDScript parsing and linting and does not monitor asset pipelines or code concealed in media files~\cite{gdscriptToolkit}. As a result, both tools miss our attack, which executes during import via non-code assets rather than static source files. Similarly, MobSF and Meta-detector, which analyze mobile and VR binaries and known malware patterns~\cite{MobSF_repo}, report no malicious behavior, showing that platform-level scanners fail to capture \system-based attacks that manifest through engine-level import and build execution rather than suspicious permissions or API misuse.

%% file: Table/alg1_unity.tex
\begin{table}[t]
\caption{Unity \ATFs from Algorithm~\ref{alg:atf}}
\label{tab:UNITY_IMPs}
\centering
\setlength{\tabcolsep}{8pt}
\resizebox{\columnwidth}{!}{
\begin{threeparttable}
\begin{tabular}{|c|c|l|c|}
\hline
\textbf{Group} & \textbf{ID} & \textbf{Class.Method} & \textbf{Class} \\ \hline

\multirow{25}{*}{Import}
& 1 & AssetPostprocessor.OnPostprocessAllAssets()  & Lifecycle \\ \cline{2-4}
& 2 & AssetPostprocessor.OnPreprocessAsset()  & Configuration \\ \cline{2-4}
& 3 & AssetPostprocessor.OnPreprocessTexture()  & Configuration \\ \cline{2-4}
& 4 & AssetPostprocessor.OnPostprocessTexture()  & Processing \\ \cline{2-4}
& 5 & AssetPostprocessor.OnPreprocessModel()  & Configuration \\ \cline{2-4}
& 6 & ScriptedImporter.OnImportAsset()  & Processing \\ \cline{2-4}
& 7 & AssetPostprocessor.OnPostprocessModel()  & Processing \\ \cline{2-4}
& 8 &  AssetPostprocessor.OnPostprocessMaterial()  & Processing \\ \cline{2-4}
& 9 & AssetPostprocessor.OnPreprocessAnimation()  & Configuration \\ \cline{2-4}
& 10 & AssetPostprocessor.OnPostprocessAnimation()  & Processing \\ \cline{2-4}
& 11 & AssetPostprocessor.OnPreprocessAudio()  & Configuration \\ \cline{2-4}
& 12 & AssetPostprocessor.OnPostprocessAudio()  & Processing \\ \cline{2-4}
& 13 & AssetPostprocessor.OnPreprocessSprites()  & Configuration \\ \cline{2-4}
& 14 & AssetPostprocessor.OnPostprocessSprites()  & Processing \\ \cline{2-4} & 
15 & AssetPostprocessor.OnPostprocessCubemap()  & Processing \\ \cline{2-4} &

16 & AssetPostprocessor.OnAssignMaterialModel()  & Processing \\ \cline{2-4} &
17 & AssetPostprocessor.OnPostprocessMeshHierarchy()   & Processing \\ \cline{2-4} &
18 & AssetPostprocessor.OnPostprocessPrefab()  & Processing \\ \cline{2-4} 
&
19 &
AssetPostprocessor.OnPostprocessSpeedTree()  & Processing \\ \cline{2-4} 
&
20 &
AssetPostprocessor.OnPostprocessTexture2DArray()   & Processing \\ \cline{2-4} 
&
21 &
AssetPostprocessor.OnPostprocessTexture3D()    & Processing \\ \cline{2-4} 
&
22 &
AssetPostprocessor.OnPreprocessCameraDescription()     & Processing \\ \cline{2-4} 
&
23 &
AssetPostprocessor.OnPreprocessLightDescription()     & Processing \\ \cline{2-4} 
&
24 &
AssetPostprocessor.OnPreprocessMaterialDescription()    & Processing \\ \cline{2-4} 
&
25 &
AssetPostprocessor.OnPreprocessSpeedTree()    & Configuration \\ \cline{2-4}

\hline

\multirow{4}{*}{Export}
& 26 & BuildPipeline.OnPreprocessBuild()  & Orchestration \\ \cline{2-4}
& 27 & BuildPipeline.OnProcessScene()  & Packaging \\ \cline{2-4}
& 28 & BuildPipeline.OnPostprocessBuild()  & Orchestration \\ \cline{2-4}
& 29 & BuildPipeline.OnFilterAssemblies()  & Packaging \\ \hline

\end{tabular}
\end{threeparttable}}
\end{table}

%% file: Table/alg1_ue.tex
\begin{table}[t]
\caption{UE \ATFs from Algorithm~\ref{alg:atf}}
\label{tab:UE_IMPs}
\centering
\setlength{\tabcolsep}{8pt}
\resizebox{\columnwidth}{!}{
\begin{threeparttable}
\begin{tabular}{|c|c|l|c|}
\hline
\textbf{Group} & \textbf{ID} & \textbf{Class.Method} & \textbf{Class} \\ \hline

\multirow{4}{*}{Import}

& 30 & FEditorDelegates.OnAssetPostImport()  & Lifecycle \\ \cline{2-4}
& 31 & FEditorDelegates.OnAssetReimport()  & Lifecycle \\ \cline{2-4}
& 32 & FEditorDelegates.OnAssetPreImport()  & Lifecycle \\ \cline{2-4}
& 33 & UImportSubsystem.OnAssetPostLODImport()  & Lifecycle \\ \hline

\multirow{2}{*}{Export}
& 34 & UBT.PreBuildSteps()  & Orchestration \\ \cline{2-4}
& 35 & UBT.PostBuildSteps()  & Orchestration \\ \hline

\end{tabular}
\end{threeparttable}}
\end{table}

%% file: Table/alg1_gd.tex
\begin{table}[t]
\caption{Godot \ATFs from Algorithm~\ref{alg:atf}}
\label{tab:GODOT_IMPs}
\centering
\setlength{\tabcolsep}{10pt}
\resizebox{\columnwidth}{!}{
\begin{threeparttable}
\begin{tabular}{|c|c|l|c|}
\hline
\textbf{Group} & \textbf{ID} & \textbf{Class.Method} & \textbf{Class} \\ \hline

\multirow{18}{*}{Import}
& 36 & \textcolor{black}{EditorImportPlugin.\_can\_import\_threaded()}  & Configuration \\ \cline{2-4}
& 37 & \textcolor{black}{EditorImportPlugin.\_get\_import\_options()}  & Configuration \\ \cline{2-4}
& 38 & \textcolor{black}{EditorImportPlugin.\_get\_import\_order()}  & Configuration \\ \cline{2-4}
& 39 & \textcolor{black}{EditorImportPlugin.\_get\_importer\_name()}  & Configuration \\ \cline{2-4}
& 40 & \textcolor{black}{EditorImportPlugin.\_get\_recognized\_extensions()}  & Configuration \\ \cline{2-4}
& 41 & \textcolor{black}{EditorImportPlugin.\_get\_resource\_type()}  & Configuration \\ \cline{2-4}
& 42 & \textcolor{black}{EditorImportPlugin.\_get\_save\_extension()}  & Configuration \\ \cline{2-4}
& 43 & \textcolor{black}{EditorImportPlugin.\_import()}  & Processing \\ \cline{2-4}
& 44 & \textcolor{black}{EditorSceneFormatImporter.\_get\_extensions()}  & Configuration \\ \cline{2-4}
& 45 & \textcolor{black}{EditorSceneFormatImporter.\_get\_import\_options()}  & Configuration \\ \cline{2-4}
& 46 & \textcolor{black}{EditorSceneFormatImporter.\_import\_scene()}  & Processing \\ \cline{2-4}
& 47 & \textcolor{black}{EditorScenePostImportPlugin.\_get\_import\_options()}  & Configuration \\ \cline{2-4}
& 48 & \textcolor{black}{EditorScenePostImportPlugin.\_get\_internal\_import\_options()}  & Configuration \\ \cline{2-4}
& 49 & \textcolor{black}{EditorScenePostImportPlugin.\_internal\_process()}  & Processing \\ \cline{2-4}
& 50 & \textcolor{black}{EditorScenePostImportPlugin.\_post\_process()}  & Processing \\ \cline{2-4}
& 51 & \textcolor{black}{EditorScenePostImportPlugin.\_pre\_process()}  & Processing \\ \cline{2-4}
& 52 & \textcolor{black}{EditorImportPlugin.\_get\_format\_version()}  & Configuration \\ \cline{2-4}
& 53 & \textcolor{black}{EditorImportPlugin.\_get\_priority()}  & Configuration \\ \cline{2-4}

\hline

\multirow{35}{*}{Export}
& 54 & \textcolor{black}{EditorExportPlatformExtension.\_cleanup()}  & Orchestration \\ \cline{2-4}
& 55 & \textcolor{black}{EditorExportPlatformExtension.\_export\_pack()}  & Packaging \\ \cline{2-4}
& 56 & \textcolor{black}{EditorExportPlatformExtension.\_get\_export\_options()}  & Targeting \\ \cline{2-4}
& 57 & \textcolor{black}{EditorExportPlatformExtension.\_get\_name()}  & Targeting \\ \cline{2-4}
& 58 & \textcolor{black}{EditorExportPlatformExtension.\_get\_options\_count()}  & Targeting \\ \cline{2-4}
& 59 & \textcolor{black}{EditorExportPlatformExtension.\_get\_platform\_features()}  & Targeting \\ \cline{2-4}
& 60 & \textcolor{black}{EditorExportPlatformExtension.\_get\_preset\_features()}  & Targeting \\ \cline{2-4}
& 61 & \textcolor{black}{EditorExportPlatformExtension.\_poll\_export()}  & Targeting \\ \cline{2-4}
& 62 & \textcolor{black}{EditorExportPlatformExtension.\_should\_update\_export\_options()}  & Targeting \\ \cline{2-4}
& 63 & \textcolor{black}{EditorExportPlugin.\_begin\_customize\_resources()}  & Packaging \\ \cline{2-4}
& 64 & \textcolor{black}{EditorExportPlugin.\_begin\_customize\_scenes()}  & Packaging \\ \cline{2-4}
& 65 & \textcolor{black}{EditorExportPlugin.\_export\_begin()}  & Orchestration \\ \cline{2-4}
& 66 & \textcolor{black}{EditorExportPlugin.\_export\_end()}  & Orchestration \\ \cline{2-4}
& 67 & \textcolor{black}{EditorExportPlugin.\_export\_file()}  & Packaging \\ \cline{2-4}
& 68 & \textcolor{black}{EditorExportPlugin.\_get\_export\_features()}  & Targeting \\ \cline{2-4}
& 69 & \textcolor{black}{EditorExportPlugin.\_get\_export\_options()}  & Targeting \\ \cline{2-4}
& 70 & \textcolor{black}{EditorExportPlugin.\_get\_export\_options\_overrides()}  & Targeting \\ \cline{2-4}
& 71 & \textcolor{black}{EditorExportPlugin.\_get\_name()}  & Targeting \\ \cline{2-4}
& 72 & \textcolor{black}{EditorExportPlugin.\_should\_update\_export\_options()}  & Targeting \\ \cline{2-4}
& 73 & \textcolor{black}{EditorExportPlugin.\_supports\_platform()}  & Targeting \\ \cline{2-4}
& 74 & \textcolor{black}{EditorExportPlugin.\_get\_customization\_configuration\_hash()}  & Targeting \\ \cline{2-4}
& 75 & \textcolor{black}{EditorExportPlugin.\_customize\_resource()}  & Packaging \\ \cline{2-4}
& 76 & \textcolor{black}{EditorExportPlugin.\_customize\_scene()}  & Packaging \\ \cline{2-4}
& 77 & \textcolor{black}{EditorExportPlugin.\_end\_customize\_resources()}  & Packaging \\ \cline{2-4}
& 78 & \textcolor{black}{EditorExportPlugin.\_end\_customize\_scenes()}  & Packaging \\ \cline{2-4}

& 79 & \textcolor{black}{EditorExportPlatformExtension.\_export\_pack\_patch()}  & Packaging \\ \cline{2-4}
& 80 & \textcolor{black}{EditorExportPlatformExtension.\_export\_project()}  & Packaging \\ \cline{2-4}
& 81 & \textcolor{red}{EditorExportPlatformExtension.\_export\_zip()}  & Packaging \\ \cline{2-4}
& 82 & \textcolor{red}{EditorExportPlatformExtension.\_export\_zip\_patch()}  & Packaging \\ \cline{2-4}
& 83 & \textcolor{black}{EditorExportPlugin.\_get\_android\_dependencies()}  & Packaging \\ \cline{2-4}
& 84 & \textcolor{black}{EditorExportPlugin.\_get\_android\_libraries()}  & Packaging \\ \cline{2-4}
& 85 & \textcolor{black}{EditorExportPlugin.\_get\_export\_option\_visibility()}  & Targeting \\ \cline{2-4}
& 86 & \textcolor{black}{EditorExportPlugin.\_get\_export\_option\_warning()}  & Targeting \\ \cline{2-4}
& 87 & \textcolor{red}{entry\_symbol in .gdextension}  & Orchestration \\ \cline{2-4}
& 88 & \textcolor{black}{EditorExportPlatformExtension.\_can\_export()}  & Targeting \\ \cline{2-4}
 \hline

\end{tabular}
\end{threeparttable}}
\end{table}

%% file: Table/arg2_gd.tex
\begin{table}[t]
\caption{Godot \ATFs from Algorithm~\ref{alg:godot_atf}}
\label{tab:GODOT_IMPs_2}
\centering
\setlength{\tabcolsep}{14pt}
\resizebox{\columnwidth}{!}{
\begin{threeparttable}
\begin{tabular}{|c|c|l|c|}
\hline
\textbf{Group} & \textbf{\#} & \textbf{\ATFs} & \textbf{Class} \\ \hline

\multirow{18}{*}{Import}
& 1 & \textcolor{black}{EditorImportPlugin.\_get\_import\_options()}  & Configuration \\ \cline{2-4}
& 2 & \textcolor{black}{EditorImportPlugin.\_get\_priority()}  & Configuration \\ \cline{2-4}
& 3 & \textcolor{black}{EditorImportPlugin.\_get\_resource\_type()}  & Configuration \\ \cline{2-4}
& 4 & \textcolor{black}{EditorImportPlugin.\_get\_save\_extension()}  & Configuration \\ \cline{2-4}
& 5 & \textcolor{black}{EditorImportPlugin.\_import()}  & Processing \\ \cline{2-4}
& 6 & \textcolor{black}{EditorSceneFormatImporter.\_get\_import\_options()}  & Configuration \\ \cline{2-4}
& 7 & \textcolor{black}{EditorSceneFormatImporter.\_import\_scene()}  & Processing \\ \cline{2-4}
& 8 & EditorSceneFormatImporter.\_get\_extensions()  & Configuration \\ \cline{2-4}
& 9 & \textcolor{black}{EditorScenePostImportPlugin.\_get\_import\_options()}  & Configuration \\ \cline{2-4}
& 10 & \textcolor{black}{EditorScenePostImportPlugin.\_get\_internal\_import\_options()}  & Configuration \\ \cline{2-4}
& 11 & \textcolor{black}{EditorScenePostImportPlugin.\_internal\_process()}  & Processing \\ \cline{2-4}
& 12 & \textcolor{black}{EditorScenePostImportPlugin.\_post\_process()}  & Processing \\ \cline{2-4}
& 13 & \textcolor{black}{EditorScenePostImportPlugin.\_pre\_process()}  & Processing \\ \cline{2-4}
& 14 & \textcolor{black}{EditorImportPlugin.\_get\_format\_version()}  & Configuration \\ \cline{2-4}
& 15 & \textcolor{black}{EditorImportPlugin.\_get\_import\_order()}  & Configuration \\ \cline{2-4}
& 16 & \textcolor{black}{EditorImportPlugin.\_get\_importer\_name()}  & Configuration \\ \cline{2-4}
& 17 & \textcolor{black}{EditorImportPlugin.\_can\_import\_threaded()}  & Configuration \\ \cline{2-4}
& 18 & \textcolor{black}{EditorImportPlugin.\_get\_recognized\_extensions()}  & Configuration \\ \cline{2-4}
\hline

\multirow{35}{*}{Export}
& 19 & \textcolor{black}{EditorExportPlatformExtension.\_cleanup()}  & Orchestration \\ \cline{2-4}
& 20 & \textcolor{black}{EditorExportPlatformExtension.\_export\_pack()}  & Packaging \\ \cline{2-4}
& 21 & \textcolor{black}{EditorExportPlatformExtension.\_get\_platform\_features()}  & Targeting \\ \cline{2-4}
& 22 & \textcolor{black}{EditorExportPlatformExtension.\_get\_preset\_features()}  & Targeting \\ \cline{2-4}
& 23 & \textcolor{black}{EditorExportPlatformExtension.\_get\_options\_count()}  & Targeting \\ \cline{2-4}
& 24 & \textcolor{black}{EditorExportPlatformExtension.\_get\_name()}  & Targeting \\ \cline{2-4}
& 25 & \textcolor{black}{EditorExportPlatformExtension.\_get\_export\_options()}  & Targeting \\ \cline{2-4}
& 26 & EditorExportPlatformExtension.\_should\_update\_export\_options()  & Targeting \\ \cline{2-4}
& 27 & \textcolor{black}{EditorExportPlatformExtension.\_poll\_export()}  & Targeting \\ \cline{2-4}
& 28 & \textcolor{black}{EditorExportPlugin.\_begin\_customize\_resources()}  & Packaging \\ \cline{2-4}
& 29 & \textcolor{black}{EditorExportPlugin.\_begin\_customize\_scenes()}  & Packaging \\ \cline{2-4}
& 30 & \textcolor{black}{EditorExportPlugin.\_export\_begin()}  & Orchestration \\ \cline{2-4}
& 31 & \textcolor{black}{EditorExportPlugin.\_export\_end()}  & Orchestration \\ \cline{2-4}
& 32 & \textcolor{black}{EditorExportPlugin.\_export\_file()}  & Packaging \\ \cline{2-4}
& 33 & \textcolor{black}{EditorExportPlugin.\_get\_export\_features()}  & Targeting \\ \cline{2-4}
& 34 & \textcolor{black}{EditorExportPlugin.\_get\_export\_options()}  & Targeting \\ \cline{2-4}
& 35 & \textcolor{black}{EditorExportPlugin.\_should\_update\_export\_options()}  & Targeting \\ \cline{2-4}
& 36 & \textcolor{black}{EditorExportPlugin.\_get\_name()}  & Targeting \\ \cline{2-4}
& 37 & \textcolor{black}{EditorExportPlugin.\_supports\_platform()}  & Targeting \\ \cline{2-4}
& 38 & \textcolor{black}{EditorExportPlugin.\_get\_customization\_configuration\_hash()}  & Targeting \\ \cline{2-4}
& 39 & \textcolor{black}{EditorExportPlugin.\_customize\_resource()}  & Packaging \\ \cline{2-4}
& 40 & \textcolor{black}{EditorExportPlugin.\_customize\_scene()}  & Packaging \\ \cline{2-4}
& 41 & \textcolor{black}{EditorExportPlugin.\_end\_customize\_resources()}  & Packaging \\ \cline{2-4}
& 42 & \textcolor{black}{EditorExportPlugin.\_end\_customize\_scenes()}  & Packaging \\ \cline{2-4}
& 43 & \textcolor{black}{entry\_symbol in .gdextension}  & Orchestration \\ \cline{2-4}
& 44 & \textcolor{black}{EditorExportPlugin.\_get\_export\_options\_overrides()}  & Targeting \\ \cline{2-4}
& 45 & \textcolor{black}{EditorExportPlugin.\_get\_android\_dependencies()}  & Packaging \\ \cline{2-4}
& 46 & \textcolor{black}{EditorExportPlugin.\_get\_android\_libraries()}  & Packaging \\ \cline{2-4}
& 47 & \textcolor{black}{EditorExportPlugin.\_get\_export\_option\_visibility()}  & Targeting \\ \cline{2-4}
& 48 & \textcolor{black}{EditorExportPlugin.\_get\_export\_option\_warning()}  & Targeting \\ \cline{2-4}
& 49 & \textcolor{black}{EditorExportPlatformExtension.\_export\_pack\_patch()}  & Packaging \\ \cline{2-4}
& 50 & \textcolor{black}{EditorExportPlatformExtension.\_export\_project()}  & Packaging \\ \cline{2-4}
& 51 & \textcolor{black}{EditorExportPlatformExtension.\_export\_zip()}  & Packaging \\ \cline{2-4}
& 52 & \textcolor{black}
{EditorExportPlatformExtension.\_export\_zip\_patch()}  & Packaging \\ \cline{2-4}

& 53 & \textcolor{black}{EditorExportPlatformExtension.\_can\_export()}  & Targeting \\ \cline{2-4}

\hline

\end{tabular}

\begin{tablenotes}
\item 
\textcolor{black}{\textbf{Black}} denotes correctly identified IMPs (true positive);
\textcolor{blue}{\textbf{Blue}} denotes callbacks extracted by our approach that are not IMPs (false positives); \textcolor{red}{\textbf{Red}} denotes IMPs not extracted by our approach (false negatives).
\end{tablenotes}
\end{threeparttable}}
\end{table}